\documentclass[11pt,a4paper]{article}
\PassOptionsToPackage{hypertexnames=false}{hyperref}
\usepackage{jheppub}
\usepackage[T1]{fontenc}
\usepackage[utf8]{inputenc}
\usepackage[english]{babel}
\usepackage{lmodern}
\usepackage{amsthm,mathtools}
\usepackage{xcolor,tikz}
\usetikzlibrary{decorations.pathmorphing}
\usepackage{placeins,booktabs}

\newcommand{\Hh}{\mathbb{H}^3}
\newcommand{\Q}{\mathbb{Q}}
\newcommand{\Li}{\operatorname{Li}}
\newcommand{\dd}{\mathrm{d}}
\title{A Laplacian bootstrap for the soft anomalous dimension}
\author{Song He}
\author{and Yuyu Mo}
\affiliation{New Cornerstone Laboratory, Institute of Theoretical Physics,\\
Chinese Academy of Sciences, Beijing 100190, China}
\emailAdd{songhe@itp.ac.cn}
\emailAdd{moyuyu@itp.ac.cn}
\abstract{We derive an inhomogeneous Laplace equation satisfied directly by the renormalized three-loop quadrupole contribution to the soft
anomalous dimension, based on the correspondence between Wilson lines and static color charges in hyperbolic space. We illustrate the power of the equation for the case involving one massive and three massless Wilson lines, where the source is given in terms of a weight-three seed function
of a single kinematic variable. Together with physical first-entry
conditions and the known massless limit, these constraints uniquely
determine the complete weight-five quadrupole function within a
pure-polylogarithmic ansatz over a twelve-letter alphabet, including the
terms invisible to the symbol. We further extend this framework to configurations with several massive Wilson lines by deriving the
corresponding sources, providing a new avenue for computing unknown multi-mass soft anomalous dimensions.}
\hypersetup{pdftitle={A Laplacian bootstrap for the soft anomalous dimension},pdfauthor={Song He and Yuyu Mo}}
\let\journalcontents\tableofcontents
\renewcommand{\tableofcontents}{{\linespread{1}\selectfont\journalcontents}}

\begin{document}
\maketitle
\clearpage

\section{Introduction}
\label{sec:intro}

Infrared divergences of gauge-theory scattering amplitudes govern universal long-distance singularities and all-order resummation for multi-leg collider processes~\cite{Catani98,StermanTejedaYeomans03,AybatDixonSterman06,GardiMagnea,BecherNeubert09}, including heavy-flavor production in association with jets~\cite{TopJetMatrix22,TopJetResum26}. Because soft gluon emissions depend only on the directions and color charges of the hard external partons and not on their spins, these singularities are universal across Quantum Chromodynamics (QCD) and general gauge theories. In the soft approximation, they are captured by the ultraviolet renormalization of correlation functions of semi-infinite Wilson lines meeting at a common cusp, whose renormalization-group evolution is governed by the soft anomalous dimension (SAD)~\cite{Polyakov80,DotsenkoVergeles80,BrandtNeriSato,KorchemskyRadyushkin87,GardiEtAl}. At one and two loops, the SAD receives contributions only from two-line dipole and three-line correlations; genuine four-parton quadrupole correlations first appear at three loops~\cite{BecherNeubertMassive09,MitovStermanSung09,FerrogliaEtAl09,DixonGardiMagnea10,AlmelidDuhrGardi16,LiuSchalch}. Recent work has determined the three-loop massless quadrupole via the polylogarithmic bootstrap~\cite{AlmelidEtAl}, computed the one-mass three-loop quadrupole (one massive and three lightlike lines) in a twelve-letter rational alphabet using the method of regions~\cite{Regions,GardiZhu}, and developed an analytic function-level bootstrap based on sequential discontinuities~\cite{GardiEtAl}.

In multi-loop calculations, differential equations are usually formulated for individual Feynman master integrals~\cite{Kotikov91,Remiddi97,GehrmannRemiddi00,Henn13}. Here we ask a more direct question: \emph{does the complete, renormalized soft anomalous dimension itself satisfy a simple differential equation?} Rather than inferring a differential relation \textit{a posteriori} from a known polylogarithmic result, we derive the equation directly from the underlying gauge-theory dynamics and use it to reconstruct the physical function.

The correspondence between Wilson lines and static color charges~\cite{BelitskyGorskyKorchemsky03} provides a natural setting for such an equation. As shown by Chien, Schwartz, Simmons-Duffin, and Stewart~\cite{ChienEtAl}, radial coordinates relate the SAD to the static interaction energy of color charges in hyperbolic space $\mathbb{H}^3 \cong \mathrm{EAdS}_3$. Varying a massive velocity moves the corresponding charge in this space. In the angular representation, the Poisson equation for the Coulomb Green function allows the Laplacian to collapse a propagator attached to that charge.

For the one-mass three-loop quadrupole, we work in angular Coulomb gauge on $S^3$ and perform MS subtraction at finite Euclidean angles. We then continue to physical kinematics and take the common lightlike limit. In this static framework, the free-exchange sector cancels in the large-rapidity limit, leaving the static transverse $H$-graph as the sole surviving connected four-attachment topology. The weight-five quadrupole function then satisfies an inhomogeneous Laplace equation in the massive velocity $v \in \mathbb{H}^3$,
\begin{equation}
 \Delta_v F^{(3)} = J_F,
 \label{eq:intro_laplace}
\end{equation}
whose explicit form is given in Eq.~\eqref{eq:source}, with a source driven solely by a single-variable weight-three function $S(r)$ (Eq.~\eqref{eq:S}). {
This differential constraint complements branch-cut and 
sequential-discontinuity methods~\citep[see, e.g.,][]{Duhr12,AbreuBrittoDuhrGardi14,BourjailyEtAl21,Bargiela25,GardiEtAl}.
Analyticity constraints act primarily on the \emph{left} end of the symbol
(the first entries), whereas}
$\Delta_v$ acts directly on the \emph{rightmost} two slots:
\begin{itemize}
 \item \emph{Symbol level:} Within the $642$-dimensional integrable weight-five symbol space defined by the twelve-letter alphabet and the physical first-entry condition~\cite[Sec.~7.2 and Table~4]{GardiEtAl}, the Laplace equation leaves only $40$ free coefficients, all of which are fixed by the known massless boundary data~\cite{AlmelidDuhrGardi16,AlmelidEtAl}. The resulting symbol agrees exactly with the one-mass result of Gardi and Zhu~\cite{GardiZhu}, without using that result as input.
 \item \emph{Function level:} The full source, including the $3\zeta_2$ period, constrains the beyond-symbol contributions. In the pure GPL/MZV class specified in Sec.~\ref{sec:function_completion}, the differential equation, physical first entries and massless boundary determine a unique function. We construct an explicit GPL representation and verify numerically that it agrees with the result of Ref.~\cite{GardiZhu}.
\end{itemize}

The geometric construction also extends to several massive Wilson lines, each equipped with its own hyperbolic Laplacian. We formulate the resulting compatibility conditions and illustrate the method on the transverse $H$-graphs for two massive and one lightlike line, showing how single-leg collapse reduces the three-line topologies while the two-line diagonal self-energy reduces to the magnetostatic field energy. This provides a starting point for computing the still unknown multi-mass soft anomalous dimension~\cite{FerrogliaEtAlLong09,HennMilloyYan24,GardiZhuProgress26,GardiEtAl}.

The remainder of the paper is organized as follows. Section~\ref{sec:setup} introduces the kinematics, color conventions and central equation. Section~\ref{sec:mechanism} derives the physical source, and Sec.~\ref{sec:reconstruction} uses the equation to reconstruct the symbol and function. Section~\ref{sec:multi_mass} considers multiple massive Wilson lines. We conclude in Sec.~\ref{sec:conclusions}; technical derivations and computational checks are collected in the appendices.

\noindent{
\textbf{Note added.}
Shortly after submitting the first version of this paper, we became aware
that a closely related d'Alembertian approach to Wilson-line correlators
had been presented by Luke Lippstreu at Prague Spring Amplitudes in
May 2026~\cite{LippstreuPrague26}. A forthcoming paper by Lippstreu and
collaborators also applies this approach to the bootstrap of the one-mass
quadrupole and is expected to appear soon. We thank Einan Gardi for
bringing this work to our attention.}
\clearpage

\section{Setup and Central Result}
\label{sec:setup}

In this section we fix our Wilson-line conventions, kinematics, and color basis, and state the inhomogeneous hyperbolic Laplace equation satisfied by the three-loop one-mass quadrupole.
\subsection{Wilson-line setup, kinematics, and color basis}

Soft infrared singularities of multi-leg gauge-theory scattering amplitudes are governed by the ultraviolet renormalization of correlators of semi-infinite Wilson lines~\cite{Polyakov80,DotsenkoVergeles80,BrandtNeriSato,KorchemskyRadyushkin87}. For an $n$-parton process with outgoing classical trajectories along four-velocities $v_i$ ($i=1,\dots,n$), each external leg is represented by the path-ordered exponential
\begin{equation}
 \Phi_i = \mathcal{P}\exp\!\left[i g_s \int_0^\infty \dd s\, v_i \cdot A^a(s v_i)\, T_i^a\right],
 \label{eq:wilson_ray}
\end{equation}
where $T_i^a$ is the color generator of parton $i$, satisfying color conservation $\sum_{i=1}^n T_i^a = 0$. Once infrared divergences are regulated, the remaining ultraviolet poles of the correlator are absorbed by a matrix-valued renormalization factor $Z$ in color space, and its renormalization-group evolution defines the soft anomalous dimension $\Gamma$:
\begin{equation}
 W_{\rm bare} = \big\langle 0 \big|\, T\big[\Phi_1 \cdots \Phi_n\big] \big| 0 \big\rangle,
 \qquad
 W_{\rm ren} = W_{\rm bare} Z,
 \qquad
 \Gamma = -Z^{-1}\frac{\dd Z}{\dd\log\mu}.
 \label{eq:wilson_setup}
\end{equation}
By non-abelian exponentiation, $\Gamma$ receives contributions exclusively from color-connected webs~\cite{GardiSmillieWhite11,GardiWebs}, and individual multi-parton color structures are extracted after constructing $Z$ and $\Gamma$ (and applying color conservation) for the full $n$-line correlator.

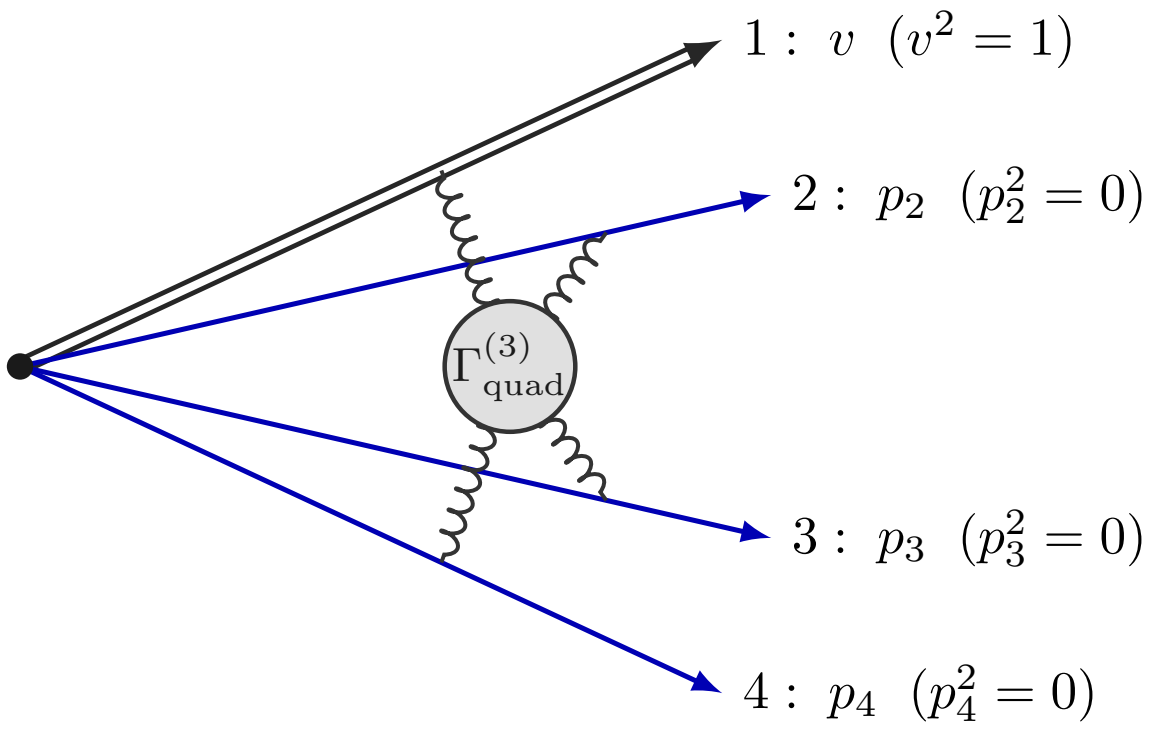
\begin{figure}[htbp]
 \centering
 \begin{tikzpicture}[
   scale=1.08,
   >=latex,
   massive/.style={double, double distance=1.5pt, line width=0.9pt, color=black!85, ->},
   massless/.style={line width=0.95pt, color=blue!70!black, ->},
   gluon/.style={decorate, decoration={coil, aspect=0.45, segment length=4.2pt, amplitude=2pt},
     line width=0.75pt, color=black!80},
   labelnode/.style={font=\small}
 ]
  \coordinate (V) at (-2.2, 0);
  \coordinate (B) at (0.8, 0);

  \coordinate (E1) at (2.1,  2.0);
  \coordinate (E2) at (2.4,  1.05);
  \coordinate (E3) at (2.4, -1.05);
  \coordinate (E4) at (2.1, -2.0);

  \coordinate (A1) at (0.38,  1.20);
  \coordinate (A2) at (1.39,  0.82);
  \coordinate (A3) at (1.39, -0.82);
  \coordinate (A4) at (0.38, -1.20);

  \draw[massive]  (V) -- (E1);
  \draw[massless] (V) -- (E2);
  \draw[massless] (V) -- (E3);
  \draw[massless] (V) -- (E4);

  \draw[gluon] (B) -- (A1);
  \draw[gluon] (B) -- (A2);
  \draw[gluon] (B) -- (A3);
  \draw[gluon] (B) -- (A4);

  \fill[black!90] (V) circle (2.3pt);

  \fill[black!12] (B) circle (0.40cm);
  \draw[line width=0.85pt, black!80] (B) circle (0.40cm);
  \node[font=\footnotesize, color=black!90] at (B) {$\Gamma_{\rm quad}^{(3)}$};

  \node[labelnode, right] at (E1) {$1:\; v \;\;(v^2 = 1)$};
  \node[labelnode, right] at (E2) {$2:\; p_2 \;\;(p_2^2 = 0)$};
  \node[labelnode, right] at (E3) {$3:\; p_3 \;\;(p_3^2 = 0)$};
  \node[labelnode, right] at (E4) {$4:\; p_4 \;\;(p_4^2 = 0)$};
 \end{tikzpicture}
 \caption{Schematic quadrupole Wilson-line configuration: one massive timelike ray ($1$, double line, $v^2=1$) and three massless lightlike rays ($2,3,4$, solid lines, $p_i^2=0$) emerging from a common junction, coupled via four soft gluons (curly lines) to a central shaded blob representing all connected three-loop four-line exchanges.}
 \label{fig:wilson_quadrupole}
\end{figure}

Expanding $\Gamma = \sum_{L\ge 1} a_s^L \Gamma^{(L)}$ in $a_s = \alpha_s/(4\pi) = g_s^2/(16\pi^2)$, our focus at three loops is the four-line quadrupole contribution $\Gamma^{(3)}_{\rm quad}$ linking one massive and three massless partons within a general multi-leg process ($n\ge 4$)~\cite{LiuSchalch,GardiZhu,GardiEtAl}. We label the massive timelike line by $1$, with unit four-velocity $v_1 = v$ ($v^2=1$, $v^0>0$), and the three massless lightlike lines by $2,3,4$, with null momenta $p_2, p_3, p_4$ (Fig.~\ref{fig:wilson_quadrupole}). Since these four legs form a subset of an $n$-parton amplitude---with no momentum-conservation constraint among them---Lorentz invariance and independent rescalings of $p_2, p_3, p_4$ leave three independent kinematic ratios~\cite{LiuSchalch,GardiZhu},
\begin{equation}
 r_{ij} = \frac{p_i \cdot p_j}{2(v\cdot p_i)(v\cdot p_j)},
 \qquad (i,j) \in \{(2,3),\,(3,4),\,(2,4)\}.
 \label{eq:invariants}
\end{equation}

To decompose $\Gamma^{(3)}_{\rm quad}$ in color space, we introduce the quadrupole operators
\begin{equation}
 Q_{(ij;kl)} = f^{\alpha\beta e}f^{\gamma\delta e}\,
 T_i^\alpha T_j^\beta T_k^\gamma T_l^\delta,
 \label{eq:quad_tensor}
\end{equation}
with generators on the same line fully symmetrized whenever indices are repeated. For four distinct legs $(1,2,3,4)$, the three pairings obey the color Jacobi identity $Q_{(23;41)} + Q_{(34;21)} - Q_{(24;31)} = 0$. Following Sec.~7.1 of Ref.~\cite{GardiEtAl}, eliminating $Q_{(34;21)}$ expresses $\Gamma^{(3)}_{\rm quad}$ in terms of two independent color structures,
\begin{equation}
 \Gamma^{(3)}_{\rm quad}
 = -Q_{(23;41)}G(r_{23},r_{34},r_{24})
   -Q_{(24;31)}G(r_{24},r_{34},r_{23}),
 \label{eq:color}
\end{equation}
where we suppress the three-loop superscript $(3)$ on stripped kinematic functions, and $G(r_{23},r_{34},r_{24}) = \mathbb{F}_2(r_{23},r_{24},r_{34})$ in the notation of Ref.~\cite{GardiEtAl}. Bose symmetry and the Jacobi relation imply that $G$ is symmetric under exchanging lines $2\leftrightarrow 4$, $G(r_{23},r_{34},r_{24}) = G(r_{34},r_{23},r_{24})$, and satisfies the cyclic identity $G(r_{23},r_{34},r_{24}) + G(r_{34},r_{24},r_{23}) + G(r_{24},r_{23},r_{34}) = 0$.

For the static-field calculation, it is convenient to pass to an antisymmetric representative $F$ that makes the exchange antisymmetry of the pair currents explicit (analogous to $F_{\rm h3}$ in Ref.~\cite{LiuSchalch}). Using the cyclic identity of $G$, the two representatives are related by the invertible transformation
\begin{align}
 F(r_{23},r_{34},r_{24})
 &= \frac{1}{3}\big[G(r_{24},r_{23},r_{34}) - G(r_{34},r_{24},r_{23})\big],
 \nonumber\\
 G(r_{23},r_{34},r_{24})
 &= F(r_{34},r_{24},r_{23}) - F(r_{24},r_{23},r_{34}),
 \label{eq:FG_relation}
\end{align}
so that $F$ obeys
\begin{align}
 F(r_{23},r_{34},r_{24}) &= -F(r_{34},r_{23},r_{24}),\nonumber\\
 F(r_{23},r_{34},r_{24}) + F(r_{34},r_{24},r_{23}) + F(r_{24},r_{23},r_{34}) &= 0.
 \label{eq:odd}
\end{align}
In two-parton collinear limits, factorization requires $F$ to approach a direction-independent limit insensitive to the remaining legs~\cite{LiuSchalch,GardiZhu}: $F(0,r,r) = -F(r,0,r)$ reduces to a constant for $p_2\parallel p_3$ or $p_3\parallel p_4$, while antisymmetry gives $F(r,r,0)=0$ for $p_2\parallel p_4$. Reconstructing $F$ at generic angles thus determines $\Gamma^{(3)}_{\rm quad}$ completely and translates directly into $\mathbb{F}_2$ via Eq.~\eqref{eq:FG_relation}.
 \subsection{The hyperbolic Laplacian and the physical source}

The unit timelike velocities of the massive parton form the hyperboloid $\Hh=\{v^\mu: v^2=1,\ v^0>0\}$. In ambient Minkowski coordinates with metric $\eta^{\mu\nu}=\operatorname{diag}(1,-1,-1,-1)$, its Laplace--Beltrami operator reads
\begin{equation}
 \Delta_v = (v^\mu v^\nu - \eta^{\mu\nu})\frac{\partial^2}{\partial v^\mu \partial v^\nu}
 + 3 v^\mu \frac{\partial}{\partial v^\mu},
 \qquad v^2 = 1.
 \label{eq:ambient_D}
\end{equation}
In the static-charge description of Sec.~\ref{sec:mechanism}, the scalar propagator attached to the massive line is a Green function of this operator; acting with $\Delta_v$ collapses it to a contact term, reducing the weight-five quadrupole problem to a weight-three source.

On functions of the cross-ratios~\eqref{eq:invariants}, $\Delta_v$ acts as
\begin{equation}
 \boxed{\begin{aligned}
 \Delta_v = 4\bigg[&\sum_{(ij)} r_{ij}^2\big((1-r_{ij})\partial_{r_{ij}}^2 - \partial_{r_{ij}}\big) \\
 &+ (2 - r_{23} - r_{34} - r_{24})\big(r_{23}r_{34}\partial_{r_{23}}\partial_{r_{34}}
 + r_{34}r_{24}\partial_{r_{34}}\partial_{r_{24}}
 + r_{23}r_{24}\partial_{r_{23}}\partial_{r_{24}}\big)\bigg],
 \end{aligned}}
 \label{eq:lapinv}
\end{equation}
where $(ij)$ runs over $(23)$, $(34)$, and $(24)$.

The source is built from a single weight-three function of one cross-ratio,
\begin{equation}
 S(r)=\frac{L^3}{6}-\frac{L^2}{2}\log(1-r)
 -L\Li_2(r)+\Li_3(r)
 +3\zeta_2\big[L-\log(1-r)\big],
 \qquad L\equiv\log(-r),
 \label{eq:S}
\end{equation}
which is real for $r<0$. On the all-outgoing physical sheet ($0<r_{ij}\leq 1$), the position-space Feynman $i0$ prescription (Appendix~\ref{app:pair}) continues $L$ to $\log r+i\pi$; other physical regions are reached by continuing the complete equation along the same branch.

Our central result is that, at general kinematics, the antisymmetric representative $F$ of Eq.~\eqref{eq:FG_relation} obeys the inhomogeneous Laplace equation, with $\Delta_v$ acting at fixed $p_2,p_3,p_4$:
\begin{equation}
 \boxed{\Delta_v F = J_F = \frac{64}{3}\Big[(3r_{23}+r_{34}-r_{24})S(r_{23})
 +(r_{24}-r_{23}-3r_{34})S(r_{34})
 +2(r_{34}-r_{23})S(r_{24})\Big].}
 \label{eq:source}
\end{equation}
Using Eq.~\eqref{eq:FG_relation} together with the invariance of $\Delta_v$ under permutations of $(2,3,4)$, the even representative $G(r_{23},r_{34},r_{24})$ satisfies
\begin{equation}
 \Delta_v G = 64\big[(r_{23}-r_{34})(S(r_{23})-S(r_{34}))
 + r_{24}(S(r_{23})+S(r_{34})-2S(r_{24}))\big],
\end{equation}
which facilitates direct matching onto the massless boundary data of Ref.~\cite{GardiEtAl}. While a constant added to $S(r)$ cancels out of Eq.~\eqref{eq:source}, the $3\zeta_2$ term in Eq.~\eqref{eq:S} is fixed by regularity of the magnetic field in Sec.~\ref{sec:method1}.

\section{Deriving the Complete Physical Source}
\label{sec:mechanism}
{
In this section we derive Eq.~\eqref{eq:source} using the radial description of Wilson lines as static color charges. We set up angular Coulomb gauge on $S^3$ and classify the three-loop diagrams in Sec.~\ref{sec:angular_setup}, apply the Laplacian to the $H$-graph in Sec.~\ref{sec:Hcollapse}, and take the analytic continuation to $\Hh$ and the lightlike limit in Sec.~\ref{sec:physicalH}. In Sec.~\ref{sec:method1} we determine the complete source from the magnetic field of a lightlike pair and collinear factorization. Technical details on the regulated Green functions and subtractions are deferred to Appendices~\ref{app:static} and~\ref{app:finiteFlux}.
}

\subsection{Angular Coulomb gauge and diagram classification}
\label{sec:angular_setup}
{
To regulate infrared divergences, we work in $d = 4 - 2\epsilon$ Euclidean dimensions at finite angles between the Wilson lines and restrict the junction to a ball of radius $R = e^T$ (corresponding to $\tau \le T$), with the analytic continuation to physical kinematics given in Appendix~\ref{app:pair}.
}
Introduce radial coordinates $x^\mu=e^\tau U^\mu$, where $U^2=1$. In four Euclidean dimensions, explicitly,
\[
 (t_E,\boldsymbol{x})=e^\tau(\cos\chi,\sin\chi\,\boldsymbol{n}),
 \qquad \boldsymbol{n}^2=1,
 \qquad \dd\Omega_3^2=\dd\chi^2+\sin^2\chi\,\dd\Omega_2^2.
\]
Since $U\cdot\dd U=0$, the flat Euclidean metric becomes
\[
 \dd s^2=e^{2\tau}\bigl(\dd\tau^2+\dd\Omega_{3-2\epsilon}^2\bigr).
\]

Under the Weyl rescaling $g_{\mu\nu} = e^{2\tau}\tilde{g}_{\mu\nu}$ in $d = 4 - 2\epsilon$ dimensions, the Yang--Mills action acquires an overall factor of $e^{-2\epsilon\tau}$ on the cylinder $\mathbb{R}_\tau \times S^{3-2\epsilon}$ (reducing to the standard Weyl-invariant result as $\epsilon \to 0$).\footnote{Since the field strength $F_{\mu\nu}^a = \partial_\mu A_\nu^a - \partial_\nu A_\mu^a + g_s f^{abc} A_\mu^b A_\nu^c$ depends only on the connection 1-form $A^a$ and carries no Weyl weight, the metric dependence of the kinetic term enters solely through $\sqrt{g}\,g^{\mu\alpha}g^{\nu\beta} = e^{d\tau} e^{-4\tau}\sqrt{\tilde{g}}\,\tilde{g}^{\mu\alpha}\tilde{g}^{\nu\beta} = e^{-2\epsilon\tau}\sqrt{\tilde{g}}\,\tilde{g}^{\mu\alpha}\tilde{g}^{\nu\beta}$.}

In flat Euclidean coordinates $x^\mu$, each Wilson ray moves outward along a fixed direction $U_i$, whereas in radial coordinates $x^\mu = e^\tau U^\mu$ on $\mathbb{R}_\tau \times S^{3-2\epsilon}$ (treating $\tau$ as time and $U \in S^{3-2\epsilon}$ as spatial position), the ray sits at a fixed point on the sphere and evolves purely in $\tau$ ($\dd U_i/\dd\tau = 0$, $A_\mu \dd x^\mu = A_\tau \dd\tau$).

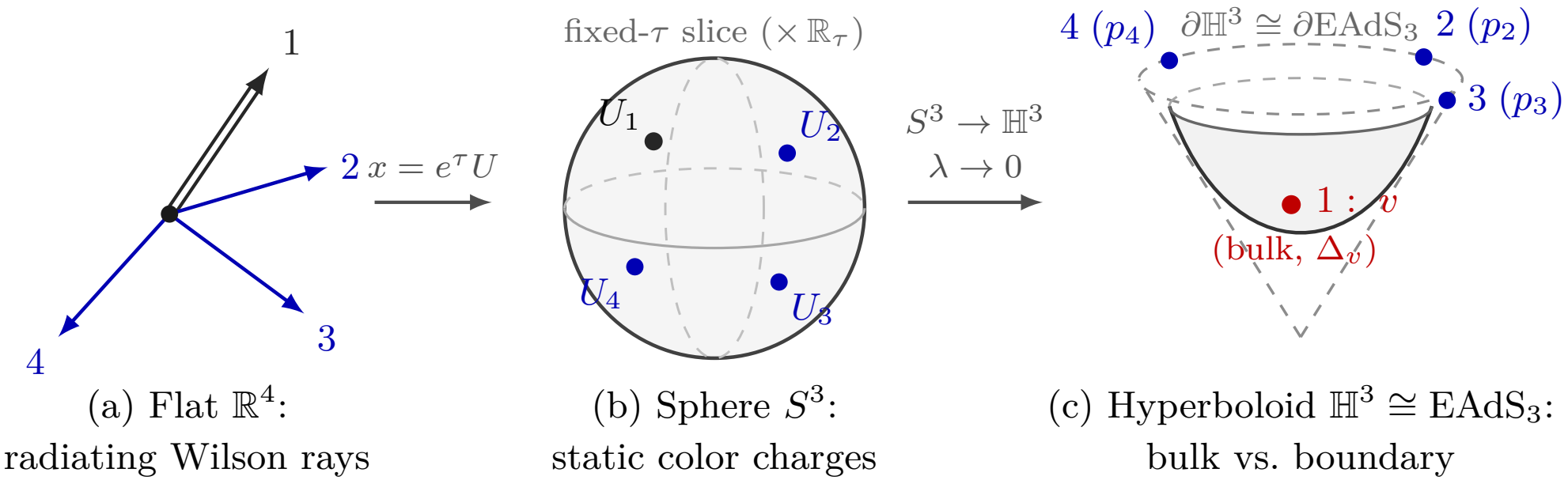
\begin{figure}[!htbp]
 \centering
 \begin{tikzpicture}[
   scale=0.98,
   >=latex,
   massive/.style={double, double distance=1.3pt, line width=0.8pt, color=black!85, ->},
   massless/.style={line width=0.85pt, color=blue!70!black, ->},
   lbl/.style={font=\footnotesize}
 ]
  \begin{scope}[xshift=0cm]
   \coordinate (O) at (0,0);
   \draw[massive]  (O) -- (0.85,  1.25) node[above right=-1pt, lbl] {$1$};
   \draw[massless] (O) -- (1.35,  0.40) node[right=-1pt, lbl] {$2$};
   \draw[massless] (O) -- (1.15, -0.85) node[below right=-1pt, lbl] {$3$};
   \draw[massless] (O) -- (-0.95, -1.05) node[below left=-1pt, lbl] {$4$};
   \fill[black!90] (O) circle (2.1pt);
   \node[font=\footnotesize, align=center] at (0.15, -1.85) {(a) Flat $\mathbb{R}^4$:\\radiating Wilson rays};
  \end{scope}

  \draw[->, line width=0.8pt, black!70] (1.75, 0.1) -- (2.75, 0.1)
    node[midway, above=2pt, font=\scriptsize] {$x = e^\tau U$};

  \begin{scope}[xshift=4.65cm]
   \fill[black!4] (0, 0.05) circle (1.28cm);
   \draw[black!75, line width=0.85pt] (0, 0.05) circle (1.28cm);
   \draw[black!35, line width=0.6pt] (-1.28, 0.05) arc (180:360:1.28 and 0.34);
   \draw[black!25, dashed, line width=0.55pt] (-1.28, 0.05) arc (180:0:1.28 and 0.34);
   \draw[black!25, dashed, line width=0.55pt] (0, 0.05) ellipse (0.42 and 1.28);

   \fill[black!85] (-0.52,  0.62) circle (2.2pt);
   \node[lbl, above left=-1pt] at (-0.52, 0.62) {$U_1$};

   \fill[blue!70!black] ( 0.62,  0.52) circle (2.1pt);
   \node[lbl, blue!70!black, above right=-1pt] at (0.62, 0.52) {$U_2$};

   \fill[blue!70!black] ( 0.55, -0.58) circle (2.1pt);
   \node[lbl, blue!70!black, below right=-1pt] at (0.55, -0.58) {$U_3$};

   \fill[blue!70!black] (-0.68, -0.45) circle (2.1pt);
   \node[lbl, blue!70!black, below left=-1pt] at (-0.68, -0.45) {$U_4$};

   \node[font=\scriptsize, black!60] at (0, 1.54) {fixed-$\tau$ slice ($\times\,\mathbb{R}_\tau$)};
   \node[font=\footnotesize, align=center] at (0, -1.85) {(b) Sphere $S^3$:\\static color charges};
  \end{scope}

  \draw[->, line width=0.8pt, black!70] (6.30, 0.1) -- (7.45, 0.1)
    node[midway, above=2pt, font=\scriptsize, align=center] {$S^3 \to \Hh$\\$\lambda \to 0$};

  \begin{scope}[xshift=9.65cm]
   \draw[black!45, dashed, line width=0.65pt] (0, -1.05) -- (-1.38, 1.15);
   \draw[black!45, dashed, line width=0.65pt] (0, -1.05) -- ( 1.38, 1.15);
   \draw[black!45, dashed, line width=0.6pt] (0, 1.15) ellipse (1.38 and 0.30);

   \fill[black!5] (-1.12, 0.92) .. controls (-0.62, -0.52) and (0.62, -0.52) .. (1.12, 0.92)
                  arc (0:-180:1.12 and 0.24) -- cycle;
   \draw[black!80, line width=0.85pt] (-1.12, 0.92) .. controls (-0.62, -0.52) and (0.62, -0.52) .. (1.12, 0.92);
   \draw[black!60, line width=0.65pt] (-1.12, 0.92) arc (180:360:1.12 and 0.24);
   \draw[black!35, dashed, line width=0.55pt] (-1.12, 0.92) arc (180:0:1.12 and 0.24);

   \fill[red!75!black] (-0.08, 0.08) circle (2.3pt);
   \node[font=\footnotesize, red!75!black, right=2pt] at (-0.08, 0.12) {$1:\; v$};
   \node[font=\scriptsize, red!75!black, below=2pt] at (-0.05, 0.04) {(bulk, $\Delta_v$)};

   \fill[blue!70!black] ( 1.05,  1.34) circle (2.1pt);
   \node[lbl, blue!70!black, above right=-1pt] at (1.05, 1.34) {$2\;(p_2)$};

   \fill[blue!70!black] ( 1.25,  0.97) circle (2.1pt);
   \node[lbl, blue!70!black, right=1pt] at (1.25, 0.97) {$3\;(p_3)$};

   \fill[blue!70!black] (-1.12,  1.31) circle (2.1pt);
   \node[lbl, blue!70!black, above left=-1pt] at (-1.12, 1.31) {$4\;(p_4)$};

   \node[font=\scriptsize, black!60] at (0, 1.62) {$\partial\Hh \cong \partial\mathrm{EAdS}_3$};
   \node[font=\footnotesize, align=center] at (0, -1.85) {(c) Hyperboloid $\Hh \cong \mathrm{EAdS}_3$:\\bulk vs.\ boundary};
  \end{scope}
 \end{tikzpicture}
 \caption{Geometric map of the four-line configuration. (a) Four radiating Wilson rays in flat Euclidean space $\mathbb{R}^4$. (b) Radial coordinates $x = e^\tau U$ map the rays to four static color charges sitting on equal footing at fixed points $U_i$ on the auxiliary sphere $S^3$ (shown at a fixed radial-time slice $\tau$). (c) Analytic continuation $S^3 \to \Hh \cong \mathrm{EAdS}_3$ and the lightlike limit $\lambda \to 0$ leave the massive ray $1$ at an interior bulk point $v$ on the velocity hyperboloid (where $\Delta_v$ acts) while pushing the three massless rays $2,3,4$ out to the conformal boundary $\partial\Hh$ along the asymptotic lightcone.}
 \label{fig:geometry_map}
\end{figure}

Thus the Wilson ray is the worldline of a static color charge on the sphere (Fig.~\ref{fig:geometry_map}(a,b)).
Each outgoing Wilson line becomes
\begin{equation}
 \Phi_i^{(E)}
 = \mathcal{P}\exp\!\left[
  i g_s \int_{-\infty}^{T} \dd\tau\, e^\tau U_i^\mu A_\mu^a(e^\tau U_i)\, T_i^a
 \right]
 = \mathcal{P}\exp\!\left[
  i g_s \int_{-\infty}^{T} \dd\tau\, \phi^a(\tau, U_i)\, T_i^a
 \right],
 \label{eq:wilson_static}
\end{equation}
where $\phi^a \equiv A_\tau^a = e^\tau U_i^\mu A_\mu^a(e^\tau U_i)$ on line $i$ (with $U_i^\mu$ a constant unit vector in $\mathbb{R}^d$).
\FloatBarrier

Decomposing the gauge field into the spatial vector $A_i$ on the auxiliary sphere and the adjoint scalar $\phi \equiv A_\tau$, the Yang--Mills action expands explicitly as
\begin{equation}
 S_{\rm YM} = \frac{1}{4}\int_{-\infty}^{T} \dd\tau\, e^{-2\epsilon\tau}
 \int_{S^{3-2\epsilon}} \dd\Omega\,
 \Big[F_{ij}F^{ij} + 2\big(\partial_\tau A_i - D_i\phi\big)^2\Big],
 \label{eq:YM_radial}
\end{equation}
where $D_i\phi = \partial_i\phi + g_s[A_i,\phi]$. The term $(D_i\phi)^2$ couples two Coulomb potentials to a spatial gluon through the cubic $\phi\phi A$ vertex. There are no purely temporal cubic or quartic vertices.

Angular Coulomb gauge, $\nabla^i A_i=0$, still allows residual gauge transformations that depend only on~$\tau$. We fix this freedom by setting the integral of $A_\tau$ over each sphere to zero,
\[
 \int_{S^{3-2\epsilon}}\dd\Omega_U\, A_\tau(\tau,U)=0
 \qquad \text{for all }\tau\le T,
\]
which removes the $l=0$ spatial constant mode on $S^{3-2\epsilon}$ while leaving all $l\ge 1$ modes untouched. In the free quadratic action on the compact sphere, integration by parts together with transversality ($\nabla^i A_i=0$) eliminates the mixed $\partial_\tau A^i\partial_i\phi$ term. Since the resulting free quadratic action for $\phi$ contains no time derivative of $\phi$, its propagator is instantaneous,
\begin{equation}
 \begin{aligned}
 D_{\tau\tau} &= e^{2\epsilon\tau}\delta(\tau - \tau') G_\epsilon(U, V),
 \qquad D_{\tau i} = 0,\\
 &-\Delta_{S,U}G_\epsilon(U,V)
 =\delta_{S^{3-2\epsilon}}(U,V)-\frac{1}{\operatorname{Vol}(S^{3-2\epsilon})}.
 \end{aligned}
 \label{eq:coulomb_prop}
\end{equation}
Here $\Delta_{S,U}$ is the Laplace--Beltrami operator on the unit sphere $S^{3-2\epsilon}$ acting on $U$, and $\operatorname{Vol}(S^{3-2\epsilon})=2\pi^{2-\epsilon}/\Gamma(2-\epsilon)$. Subtracting the uniform term ensures that the right-hand side of Eq.~\eqref{eq:coulomb_prop} integrates to zero on the compact sphere. Removing the constant ($l=0$) zero mode makes $-\Delta_{S,U}$ invertible, and the gauge condition on $A_\tau$ implies $\int_{S^{3-2\epsilon}}\dd\Omega_U\,G_\epsilon(U,V)=0$,\footnote{Integrating the free two-point function $D_{\tau\tau}(\tau,U;\tau',V)=\langle A_\tau(\tau,U)A_\tau(\tau',V)\rangle_0$ over $U\in S^{3-2\epsilon}$ vanishes by $\int_{S^{3-2\epsilon}}\dd\Omega_U\,A_\tau(\tau,U)=0$, forcing $\int_{S^{3-2\epsilon}}\dd\Omega_U\,G_\epsilon(U,V)=0$.} fixing the additive constant. By $SO(4-2\epsilon)$ rotational invariance, $G_\epsilon(U,V)$ depends only on $U\cdot V=\cos\theta$; Eq.~\eqref{eq:sphereCoulombKernel} gives the full kernel $G_\epsilon(\theta)$.

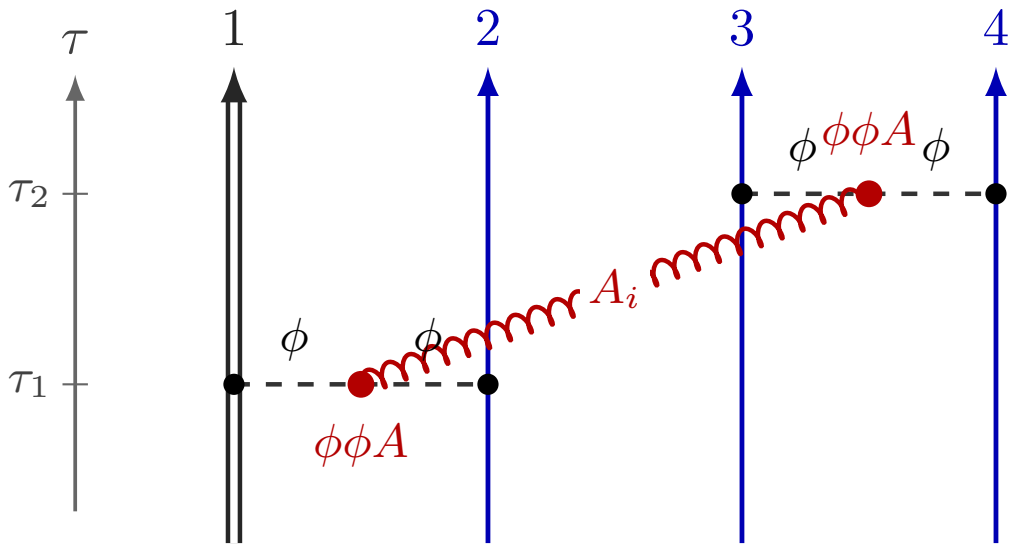
\begin{figure}[htbp]
 \centering
 \begin{tikzpicture}[
   scale=1.05,
   >=latex,
   massive/.style={double, double distance=1.4pt, line width=0.85pt, color=black!85, ->},
   massless/.style={line width=0.9pt, color=blue!70!black, ->},
   scalar/.style={dashed, line width=0.85pt, color=black!80},
   gluon/.style={decorate, decoration={coil, aspect=0.45, segment length=4.2pt, amplitude=2.1pt},
     line width=0.85pt, color=red!70!black},
   lbl/.style={font=\small}
 ]
  \draw[->, line width=0.7pt, black!60] (-1.0, 0.2) -- (-1.0, 2.95) node[above, font=\small, black!75] {$\tau$};
  \draw[black!60] (-1.08, 1.0) -- (-0.92, 1.0) node[left=3pt, font=\footnotesize, black!75] {$\tau_1$};
  \draw[black!60] (-1.08, 2.2) -- (-0.92, 2.2) node[left=3pt, font=\footnotesize, black!75] {$\tau_2$};

  \draw[massive]  (0, 0)   -- (0, 3.0)   node[above, lbl] {$1$};
  \draw[massless] (1.6, 0) -- (1.6, 3.0) node[above, lbl] {$2$};
  \draw[massless] (3.2, 0) -- (3.2, 3.0) node[above, lbl] {$3$};
  \draw[massless] (4.8, 0) -- (4.8, 3.0) node[above, lbl] {$4$};

  \draw[scalar] (0, 1.0)   -- (1.6, 1.0);
  \draw[scalar] (3.2, 2.2) -- (4.8, 2.2);

  \draw[gluon] (0.8, 1.0) -- (4.0, 2.2);

  \fill[black] (0, 1.0)   circle (1.9pt);
  \fill[black] (1.6, 1.0) circle (1.9pt);
  \fill[black] (3.2, 2.2) circle (1.9pt);
  \fill[black] (4.8, 2.2) circle (1.9pt);

  \fill[red!70!black] (0.8, 1.0) circle (2.4pt);
  \fill[red!70!black] (4.0, 2.2) circle (2.4pt);

  \node[font=\footnotesize, above] at (0.38, 1.02) {$\phi$};
  \node[font=\footnotesize, above] at (1.22, 1.02) {$\phi$};
  \node[font=\footnotesize, below=3pt, red!70!black] at (0.8, 0.98) {$\phi\phi A$};

  \node[font=\footnotesize, above] at (3.58, 2.22) {$\phi$};
  \node[font=\footnotesize, above] at (4.42, 2.22) {$\phi$};
  \node[font=\footnotesize, above=3pt, red!70!black] at (4.0, 2.22) {$\phi\phi A$};

  \node[font=\footnotesize, red!70!black, fill=white, inner sep=1.5pt] at (2.4, 1.6) {$A_i$};
 \end{tikzpicture}
 \caption{The connected $H$-graph at order $g_s^6$ ($4$ Wilson-line emissions). Four instantaneous temporal propagators $\phi \equiv A_\tau$ (dashed horizontal lines at radial times $\tau_1,\tau_2$) meet in pairs at two bulk cubic $\phi\phi A$ vertices, which are linked by a single transverse spatial gluon $A_i$ (curly line).}
 \label{fig:H_graph}
\end{figure}

\begin{figure}[htbp]
 \centering
 \begin{tikzpicture}[
   scale=0.95,
   >=latex,
   massive/.style={double, double distance=1.35pt, line width=0.8pt, color=black!85, ->},
   massless/.style={line width=0.85pt, color=blue!70!black, ->},
   scalar/.style={dashed, line width=0.85pt, color=black!80},
   lbl/.style={font=\small}
 ]
  \begin{scope}
   \draw[->, line width=0.7pt, black!60] (-0.85, 0.2) -- (-0.85, 2.85) node[above, font=\small, black!75] {$\tau$};
   \draw[black!60] (-0.93, 0.75) -- (-0.77, 0.75) node[left=2pt, font=\footnotesize, black!75] {$\tau_1$};
   \draw[black!60] (-0.93, 1.50) -- (-0.77, 1.50) node[left=2pt, font=\footnotesize, black!75] {$\tau_2$};
   \draw[black!60] (-0.93, 2.25) -- (-0.77, 2.25) node[left=2pt, font=\footnotesize, black!75] {$\tau_3$};

   \draw[massive]  (0, 0)   -- (0, 2.9)   node[above, lbl] {$1$};
   \draw[massless] (1.3, 0) -- (1.3, 2.9) node[above, lbl] {$2$};
   \draw[massless] (2.6, 0) -- (2.6, 2.9) node[above, lbl] {$3$};
   \draw[massless] (3.9, 0) -- (3.9, 2.9) node[above, lbl] {$4$};

   \draw[scalar] (0, 0.75)   -- (1.3, 0.75);
   \draw[scalar] (1.3, 1.50) -- (2.6, 1.50);
   \draw[scalar] (2.6, 2.25) -- (3.9, 2.25);

   \fill[black] (0, 0.75)   circle (1.8pt);
   \fill[black] (1.3, 0.75) circle (1.8pt);
   \fill[black] (1.3, 1.50) circle (1.8pt);
   \fill[black] (2.6, 1.50) circle (1.8pt);
   \fill[black] (2.6, 2.25) circle (1.8pt);
   \fill[black] (3.9, 2.25) circle (1.8pt);

   \node[font=\footnotesize, above] at (0.65, 0.77) {$D_{\tau\tau}$};
   \node[font=\footnotesize, above] at (1.95, 1.52) {$D_{\tau\tau}$};
   \node[font=\footnotesize, above] at (3.25, 2.27) {$D_{\tau\tau}$};
  \end{scope}

  \node[font=\large] at (4.85, 1.45) {$+$};

  \begin{scope}[xshift=5.7cm]
   \draw[massive]  (0, 0)   -- (0, 2.9)   node[above, lbl] {$1$};
   \draw[massless] (1.3, 0) -- (1.3, 2.9) node[above, lbl] {$2$};
   \draw[massless] (2.6, 0) -- (2.6, 2.9) node[above, lbl] {$3$};
   \draw[massless] (3.9, 0) -- (3.9, 2.9) node[above, lbl] {$4$};

   \draw[scalar] (1.3, 0.75) -- (2.6, 0.75);
   \draw[scalar] (0, 1.50)   -- (1.3, 1.50);
   \draw[scalar] (2.6, 2.25) -- (3.9, 2.25);

   \fill[black] (1.3, 0.75) circle (1.8pt);
   \fill[black] (2.6, 0.75) circle (1.8pt);
   \fill[black] (0, 1.50)   circle (1.8pt);
   \fill[black] (1.3, 1.50) circle (1.8pt);
   \fill[black] (2.6, 2.25) circle (1.8pt);
   \fill[black] (3.9, 2.25) circle (1.8pt);

   \node[font=\footnotesize, above] at (1.95, 0.77) {$D_{\tau\tau}$};
   \node[font=\footnotesize, above] at (0.65, 1.52) {$D_{\tau\tau}$};
   \node[font=\footnotesize, above] at (3.25, 2.27) {$D_{\tau\tau}$};
  \end{scope}

  \node[font=\large] at (10.55, 1.45) {$+\;\cdots$};
 \end{tikzpicture}
 \caption{Two radial-time orderings of three instantaneous $D_{\tau\tau}$ exchanges at order $g_s^6$. Interchanging the first two exchanges reverses the order of the generators on line 2. Equation~\eqref{eq:WexExpansion} sums all such orderings.}
 \label{fig:gaussian_exchanges}
\end{figure}
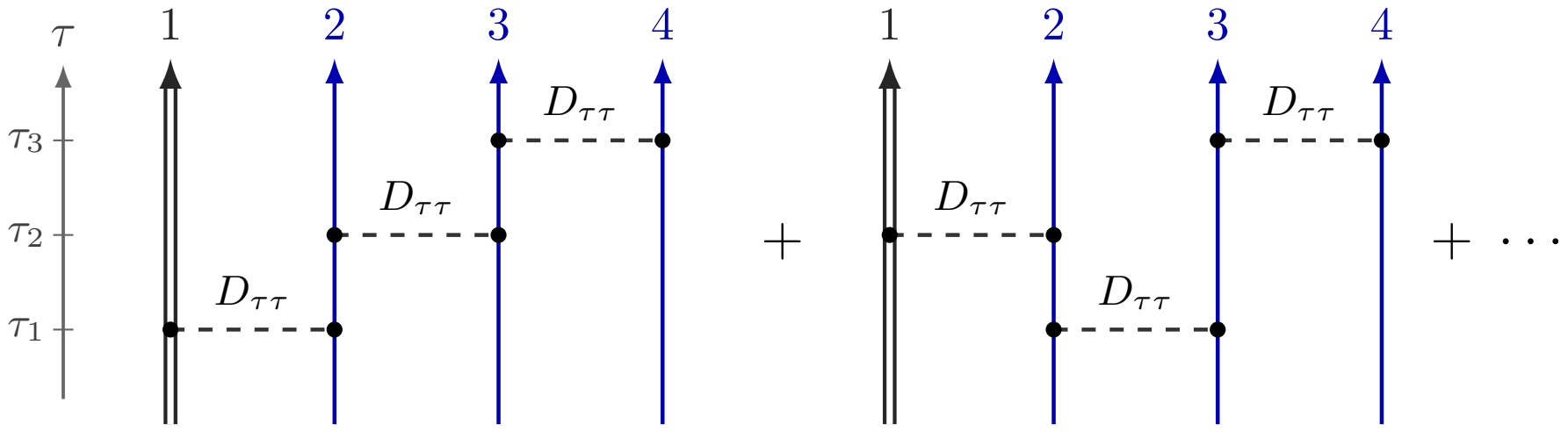

In angular Coulomb gauge, two classes of diagrams can contribute to the four-generator part of the soft anomalous dimension at order $g_s^6$. We symmetrize the generators on each line with multiple insertions.
\begin{itemize}
 \item \textbf{The transverse $H$-graph.} Four emissions meet at two $\phi\phi A$ vertices joined by a transverse gluon (Fig.~\ref{fig:H_graph}). We compute $\Gamma_H^{(3)}$ in Sec.~\ref{sec:Hcollapse}.
 \item \textbf{Free gluon exchanges.} Six emissions form three instantaneous $D_{\tau\tau}$ exchanges (Fig.~\ref{fig:gaussian_exchanges}). We derive $\Gamma_{\rm ex}^{(3)}$ in Eqs.~\eqref{eq:WexExpansion}--\eqref{eq:Gamma_ex} below.
\end{itemize}
Five emissions would require a $\phi^3$ vertex, which is absent from Eq.~\eqref{eq:YM_radial}.

\FloatBarrier

\paragraph{The free-exchange contribution.}
Let $W_{\rm ex}$ denote the sum of free exchanges, including the identity. The instantaneous propagator fixes a common emission time on the two lines in each exchange. At fixed directions $U_i$, every pair has the same time dependence $e^{2\epsilon\tau}$, so the Wick contractions up to the radial cutoff $T$ sum to an ordinary matrix exponential,
\begin{equation}
\begin{aligned}
 W_{\rm ex}
 &=\mathcal P\exp\!\left[-g_s^2\mu^{2\epsilon}\int_{-\infty}^{T}\dd\tau\,
 e^{2\epsilon\tau}\sum_{i<j}T_i\cdot T_j\,G_\epsilon(U_i,U_j)\right]\\
 &=\exp\!\left[-\frac{g_s^2\mu^{2\epsilon}e^{2\epsilon T}}{2\epsilon}
 \sum_{i<j}T_i\cdot T_j\,G_\epsilon(U_i,U_j)\right]\\
 &=\exp\!\left[a_s\left(\frac{\mathsf A}{\epsilon}
                  +\mathsf B+\epsilon\mathsf C+\cdots\right)\right].
\end{aligned}
\label{eq:WexExpansion}
\end{equation}
Expanding the regulated angular kernel at fixed $U_i$ gives
\begin{equation}
 (\mathsf A,\mathsf B,\mathsf C)
 =-8\pi^2\sum_{i<j}T_i\cdot T_j\,
 \left.\left(1,\partial_\epsilon,\tfrac12\partial_\epsilon^2\right)
 \bigl[\mu^{2\epsilon}e^{2\epsilon T}G_\epsilon(U_i,U_j)\bigr]\right|_{\epsilon=0}.
 \label{eq:ABCcoefficients}
\end{equation}
We omit the self-Casimir terms, which commute with all color operators.

Although the exponent in Eq.~\eqref{eq:WexExpansion} contains only a single gluon exchange, the noncommutativity of the color matrices generates higher-loop contributions to the soft anomalous dimension through MS subtraction. If the pole part of the exponent commuted with its regular part, multiplying $W_{\rm ex}$ by $\exp(-a_s\mathsf A/\epsilon)$ would remove all poles. At finite cusp angles, however, $\mathsf A$, $\mathsf B$ and $\mathsf C$ assign different weights to overlapping dipoles such as $T_1\cdot T_2$ and $T_2\cdot T_3$, and hence need not commute.

To see how the commutators arise, write $Z_{\rm ex}=1+\sum_{n\geq 1}a_s^n Z_n$, where each $Z_n$ contains only poles in $\epsilon$, and require $W_{\rm ex}Z_{\rm ex}$ to be finite order by order. At one loop, this fixes $Z_1=-\mathsf A/\epsilon$.

At two loops, expanding the exponential gives a simple pole $(\mathsf A\mathsf B+\mathsf B\mathsf A)/(2\epsilon)$, while the one-loop counterterm on the right contributes $-\mathsf B\mathsf A/\epsilon$. Their sum leaves $[\mathsf A,\mathsf B]/(2\epsilon)$, which $Z_2$ must cancel.

A single commutator of two dipoles contains at most three color generators. \emph{The first four-generator contribution from free exchanges therefore arises at three loops through double commutators.} At this order, a simple pole can arise from one factor of $\mathsf A/\epsilon$ and two factors of $\mathsf B$, or from two factors of $\mathsf A/\epsilon$ and one factor of $\epsilon\mathsf C$. The latter contribution requires the $O(\epsilon)$ term of the one-loop exchange in Eq.~\eqref{eq:WexExpansion}, hence the second $\epsilon$-derivative in Eq.~\eqref{eq:ABCcoefficients}.

Combining the three exchanges with the lower-order counterterm insertions and using \mbox{$\Gamma_{\rm ex}^{(3)}=6\,\operatorname{Res}_{\epsilon=0}Z_3$}, we obtain the four-generator contribution
\begin{equation}
 \boxed{\Gamma_{\rm ex}^{(3)}=[\mathsf B,[\mathsf A,\mathsf B]]
                       -[\mathsf A,[\mathsf A,\mathsf C]].}
 \label{eq:Gamma_ex}
\end{equation}
Appendix~\ref{app:exchangeMS} gives the explicit subtraction. We show in Sec.~\ref{sec:physicalH} that both double commutators vanish in the one-mass lightlike limit.

\subsection{The \texorpdfstring{$H$}{H}-graph on the sphere}
\label{sec:Hcollapse}

The two $\phi\phi A$ vertices in Fig.~\ref{fig:H_graph} exchange a spatial gluon $A_i$. In angular Coulomb gauge its propagator $D_{\perp,ab}(Y,Z)$ is transverse at both ends. In particular, $\nabla_Y^a D_{\perp,ab}(Y,Z)=0$. Here $Y,Z\in S^3$ are the vertex positions and $a,b$ the corresponding tangent indices. Since the Coulomb fields are static in four dimensions, integration over the relative radial time selects the zero-frequency component $D_\perp$ (Appendix~\ref{app:radialTimeIntegrals}).

\begin{figure}[!htbp]
 \centering
 \begin{tikzpicture}[
   >=latex, every node/.style={font=\small,text=black!85},
   scalar/.style={dashed,line width=0.9pt,draw=black!75},
   gluon/.style={decorate,decoration={coil,aspect=0.45,segment length=4.2pt,amplitude=2.1pt},line width=0.85pt,draw=red!70!black}]
  \coordinate (Y) at (0,0);
  \coordinate (Z) at (5.6,0);
  \draw[scalar] (0,1.25) -- (Y) node[midway,left=5pt] {$G_1(Y)$};
  \draw[scalar] (0,-1.25) -- (Y) node[midway,left=5pt] {$G_j(Y)$};
  \draw[scalar] (5.6,1.25) -- (Z) node[midway,right=5pt] {$G_k(Z)$};
  \draw[scalar] (5.6,-1.25) -- (Z) node[midway,right=5pt] {$G_l(Z)$};
  \draw[gluon] (Y) -- (Z);
  \fill[black!85] (0,1.25) circle (2.5pt);
  \fill[blue!70!black] (0,-1.25) circle (2.5pt);
  \fill[blue!70!black] (5.6,1.25) circle (2.5pt);
  \fill[blue!70!black] (5.6,-1.25) circle (2.5pt);
  \fill[red!70!black] (Y) circle (2.7pt);
  \fill[red!70!black] (Z) circle (2.7pt);
  \node[above=4pt] at (0,1.25) {$U_1$};
  \node[below=4pt] at (0,-1.25) {$U_j$};
  \node[above=4pt] at (5.6,1.25) {$U_k$};
  \node[below=4pt] at (5.6,-1.25) {$U_l$};
  \node[above right=4pt] at (Y) {$Y$};
  \node[above left=4pt] at (Z) {$Z$};
  \node[above=8pt,text=red!70!black] at (2.8,0) {$D_\perp(Y,Z)$};
  \node[below=9pt,font=\footnotesize] at (2.8,0) {static transverse gluon};
  \node[left=8pt] at (Y) {$J_{1j}(Y)$};
  \node[right=8pt] at (Z) {$J_{kl}(Z)$};
  \draw[blue!60!black,line width=0.65pt] (0.13,1.72) -- (0.13,1.92) -- (6.95,1.92) -- (6.95,1.72);
  \node[above=2pt,text=blue!60!black] at (3.54,1.92) {$\mathcal A^E_{kl}(Y)$ \;\footnotesize(integrate over $Z$)};
 \end{tikzpicture}
 \caption{The $H$-graph for the pairing $(1,j)$ and $(k,l)$. The two pair currents $J_{1j}(Y)$ and $J_{kl}(Z)$ are linked by $D_\perp(Y,Z)$. The upper bracket denotes the field $\mathcal A^E_{kl}(Y)$ obtained by integrating the right-hand current against $D_\perp$ over $Z\in S^3$, as in Eq.~\eqref{eq:pair_A_def}. The endpoints of the dashed scalar propagators are the fixed Wilson-line positions.}
 \label{fig:H_angular}
\end{figure}
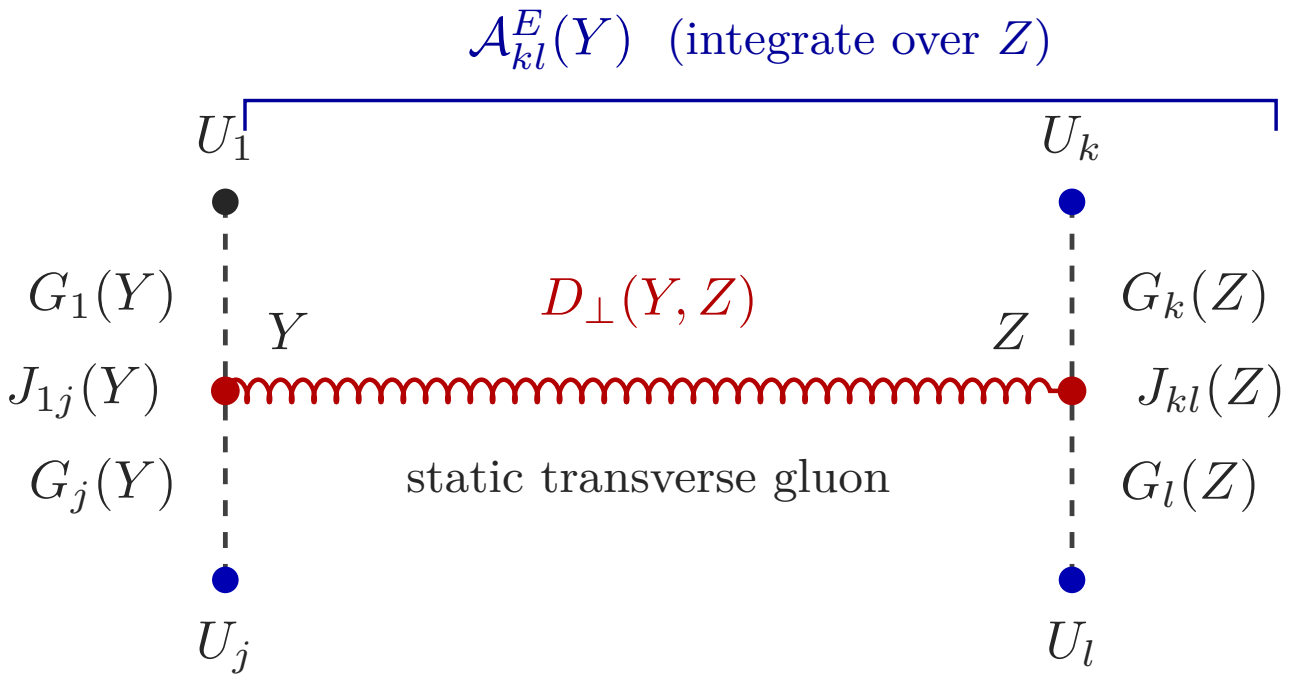

For the pairing $(1,j)$ at $Y$ and $(k,l)$ at $Z$ shown in Fig.~\ref{fig:H_angular}, the angular integral is
\begin{equation}
 \begin{aligned}
 H_{1j;kl}={}&\int_{S^3}\dd\Omega_Y\int_{S^3}\dd\Omega_Z\,
 \bigl[G_1(Y)\nabla_YG_j(Y)-G_j(Y)\nabla_YG_1(Y)\bigr]^a\\
 &\qquad\times D_{\perp,ab}(Y,Z)
 \bigl[G_k(Z)\nabla_ZG_l(Z)-G_l(Z)\nabla_ZG_k(Z)\bigr]^b .
 \end{aligned}
 \label{eq:H_two_currents}
\end{equation}
Here $G_i(Y)=G_0(U_i,Y)$ is the Coulomb potential of line $i$ at $Y$. We denote the current in the second bracket by $J_{kl}=G_k\nabla G_l-G_l\nabla G_k$. Appendix~\ref{app:pair} fixes the branch of the continued Coulomb kernels.

\paragraph{The $H$-graph contribution.}
For four distinct Wilson lines, the three pairings give
\begin{equation}
 (\log W_{\rm bare})_H
 =\frac{g_s^6}{6\epsilon}
 \sum_{(1j;kl)}Q_{(1j;kl)}\,H_{1j;kl}+O(\epsilon^0),
 \label{eq:H_pole_main}
\end{equation}
where, in the notation of Eq.~\eqref{eq:quad_tensor},
\[
 Q_{(1j;kl)}=f^{\alpha\beta e}f^{\gamma\delta e}\,
 T_1^\alpha T_j^\beta T_k^\gamma T_l^\delta,
 \qquad (1j;kl)\in\{(12;34),(13;24),(14;23)\}.
\]
The pole arises as the two vertices approach the junction together. The remaining integrals are finite, so we evaluate Eq.~\eqref{eq:H_two_currents} at $\epsilon=0$ (Appendix~\ref{app:radialTimeIntegrals}). In the MS scheme, the pole in Eq.~\eqref{eq:H_pole_main} gives
\begin{equation}
 \Gamma_H^{(3)}=-(16\pi^2)^3\sum_{(1j;kl)}Q_{(1j;kl)}\,H_{1j;kl}.
 \tag{3.8a}\label{eq:Gamma_H_MS}
\end{equation}
Section~\ref{sec:method1} uses collinear factorization to fix the contribution from graphs in which the two vertices share a light ray.

To isolate the dependence of Eq.~\eqref{eq:H_two_currents} on $U_1$, we first integrate over the vertex $Z$ in Fig.~\ref{fig:H_angular}. This gives the field at $Y$ produced by lines $k$ and $l$,
\begin{equation}
 \mathcal A^E_{kl,a}(Y)
 =\int_{S^3}\dd\Omega_Z\,D_{\perp,ab}(Y,Z)
 \bigl[G_k\nabla_ZG_l-G_l\nabla_ZG_k\bigr]^b(Z).
 \label{eq:pair_A_def}
\end{equation}
Since $D_\perp$ is transverse, $\nabla_Y\cdot\mathcal A^E_{kl}=0$.\footnote{The pair current itself satisfies $\nabla\cdot J_{kl}=G_l\delta_k-G_k\delta_l+(G_k-G_l)/(2\pi^2)$, where $\delta_i$ is supported at $U_i$. Appendix~\ref{app:transverseSources} derives the transverse projection and shows that the boundary terms vanish.}
Integrating by parts therefore makes the two terms in $J_{1j}$ contribute equally. The Laplacian at $U_1$ then acts only on the undifferentiated Green function $G_1(Y)$. Using Eq.~\eqref{eq:coulomb_prop}, we obtain
\begin{align}
 H_{1j;kl}
 &=2\int_{S^3}\dd\Omega_Y\,G_1(Y)\,
 \nabla_YG_j(Y)\cdot\mathcal A^E_{kl}(Y),
 \label{eq:H_integral}\\
 -\Delta_{S,U_1}H_{1j;kl}
 &=2\left[\nabla_YG_j(Y)\cdot\mathcal A^E_{kl}(Y)\right]_{Y=U_1}.
 \label{eq:H_collapse}
\end{align}
In Eq.~\eqref{eq:H_collapse} the delta function fixes $Y=U_1$. The constant term in Eq.~\eqref{eq:coulomb_prop} drops out because $\int_{S^3}\dd\Omega_Y\,\nabla_Y G_j\cdot\mathcal A^E_{kl}=0$ by transversality.

\newpage
\subsection{Analytic continuation and the lightlike limit}
\label{sec:physicalH}

Before taking the lightlike limit, we continue the Wilson-line directions from $S^3$ to the future unit hyperboloid $\Hh$ in Minkowski space. Let $P_i$ be outgoing, future-directed timelike momenta. Give every originally lightlike ray, including spectators, a small norm $P_i^2=\lambda^2$, keeping the massive norm fixed. Write $X_i=P_i/\sqrt{P_i^2}$, with $X_1=v$. The cusp angles are defined by
\[
 \cosh\beta_{ij}=\frac{P_i\cdot P_j}{\sqrt{P_i^2 P_j^2}}.
\]
In the complexified embedding space,
\begin{align*}
 U_i&\longrightarrow (X_i^0,-i\boldsymbol{X}_i),\qquad X_i^2=1,\quad X_i^0>0,\\
 \cos\theta_{ij}=U_i\cdot U_j&\longrightarrow X_i\cdot X_j=\cosh\beta_{ij}.
\end{align*}
The all-outgoing Feynman branch corresponds to $\theta_{ij}\to-i\beta_{ij}$. Under this map the sphere metric becomes minus the positive hyperbolic metric, so
\[
 g_{S^3}\longrightarrow-g_{\Hh},\qquad
 \Delta_{S,U_1}\longrightarrow-\Delta_v.
\]
The Green functions and their integration contours must be continued together, not by a direct replacement $S^3\to\Hh$. At an observation point $X\in\Hh$, set $\cosh\beta_j(X)=X\cdot X_j$, so $\beta_j(v)=\beta_{1j}$. Write $\Delta_H$ for the scalar Laplacian on $X$ ($\Delta_v$ at $X=v$). Away from $X_j$, Eq.~\eqref{eq:coulomb_prop} at $\epsilon=0$ gives
\[
 \Delta_H G_0(-i\beta_j(X))=-\frac{1}{2\pi^2}.
\]
The usual decaying Coulomb Green function is instead harmonic away from its source~\cite{ChienEtAl}. Appendix~\ref{app:finiteFlux} derives the magnetic field of the lightlike pair. 
As $P_i\to p_i$ and $P_i^2\to0^+$ ($i=2,3,4$), the unit directions approach the conformal boundary of $\Hh$, while $v$ remains an interior point (Fig.~\ref{fig:geometry_map}).

\FloatBarrier

\paragraph{Free gluon exchanges in the lightlike limit.}
We return to $W_{\rm ex}$ in Eq.~\eqref{eq:WexExpansion} to show that both double commutators in Eq.~\eqref{eq:Gamma_ex} vanish in the lightlike limit. By Eq.~\eqref{eq:ABCcoefficients}, the angular dependence of $\mathsf A,\mathsf B,\mathsf C$ in the exponent comes entirely from $G_\epsilon$ and its first two $\epsilon$-derivatives.

Since only line $1$ remains massive, all cusp angles $\beta_{ij}$ grow without bound as $\lambda\to0$ at fixed noncollinear kinematics. On the all-outgoing branch, Eq.~\eqref{eq:commonMatrix} of Appendix~\ref{app:exchangeLimit} gives
\begin{equation}
 G_\epsilon(-i\beta_{ij})=
 -\frac{\pi^\epsilon\Gamma(1-\epsilon)}{4\pi^2}\,\beta_{ij}
 +\text{const}(\epsilon)+O(\lambda).
 \tag{3.11a}\label{eq:exchangeKernelLimit}
\end{equation}
The constant is common to all pairs, and the error bound holds also for the first two $\epsilon$-derivatives at $\epsilon=0$.
Thus, up to $O(\lambda)$, each of $\mathsf A,\mathsf B,\mathsf C$ is a linear combination of the same two color matrices,
\begin{equation}
 \mathcal X=\sum_{i<j}\beta_{ij}\,T_i\cdot T_j,\qquad
 \mathcal K=\sum_{i<j}T_i\cdot T_j
 =\frac12\left[\left(\sum_i T_i\right)^2-\sum_i C_i\right].
 \tag{3.11b}\label{eq:exchangeColorMatrices}
\end{equation}
Both sums run over all pairs of Wilson lines, spectators included. Each dipole is invariant under total color rotations and hence commutes with $\mathcal K$. It follows that $[\mathcal X,\mathcal K]=0$.
Every surviving term in Eq.~\eqref{eq:Gamma_ex} therefore contains at least one $O(\lambda)$ remainder and at most two powers of $\log(1/\lambda)$. Before any color projection we obtain
\begin{equation}
 \Gamma_{\rm ex}^{(3)}=O\!\left(\lambda\log^2(1/\lambda)\right)
 \xrightarrow[\lambda\to0]{}0 .
 \tag{3.11c}\label{eq:exchangeVanishes}
\end{equation}

\paragraph{The physical $H$-graph source.}
For outgoing Wilson lines, setting $\theta_j=-i\beta_j(X)$ in the scalar Green function of Appendix~\ref{app:finiteKernel} gives
\begin{equation}
 G_0(-i\beta_j(X))=-\frac{K_j(X)+1/2}{4\pi^2},
 \qquad K_j(X)=(\beta_j(X)-i\pi)\coth\beta_j(X).
 \tag{3.11d}\label{eq:continuedCoulomb}
\end{equation}
Thus $\Delta_H K_j=2$ away from $X_j$ and $\nabla_a G_j\to-\nabla_a K_j/(4\pi^2)$. We strip the two scalar factors $1/(4\pi^2)$ from the continued field in Eq.~\eqref{eq:pair_A_def}, so $\mathcal A^E_{kl,a}\to A_{kl,a}/(4\pi^2)^2$. After analytic continuation, Eq.~\eqref{eq:H_collapse} becomes
\begin{equation}
 \Delta_v H_{1j;kl}
 =\frac{2}{(4\pi^2)^3}\,\nabla_v K_j(v)\cdot A_{kl}(v).
 \tag{3.11e}\label{eq:H_collapse_physical}
\end{equation}
At $X=v$, $\cosh\beta_j(v)=P_j\cdot v/\lambda\to\infty$ as $P_j\to p_j$. Hence
\begin{equation}
 \beta_j(v)=\operatorname{arccosh}\frac{P_j\cdot v}{\lambda}=\log\frac{P_j\cdot v+\sqrt{(P_j\cdot v)^2-\lambda^2}}{\lambda}
 =\log\frac{2p_j\cdot v}{\lambda}+o(1).
 \tag{3.11f}\label{eq:lightlikeRapidity}
\end{equation}
Using $\coth\beta_j=1+O(e^{-2\beta_j})$ in Eq.~\eqref{eq:continuedCoulomb} gives $K_j(v)=\log(2p_j\cdot v/\lambda)-i\pi+o(1)$. The gradient removes the $v$-independent terms, so $\nabla_v K_j(v)\to\nabla_v\log(p_j\cdot v)$.

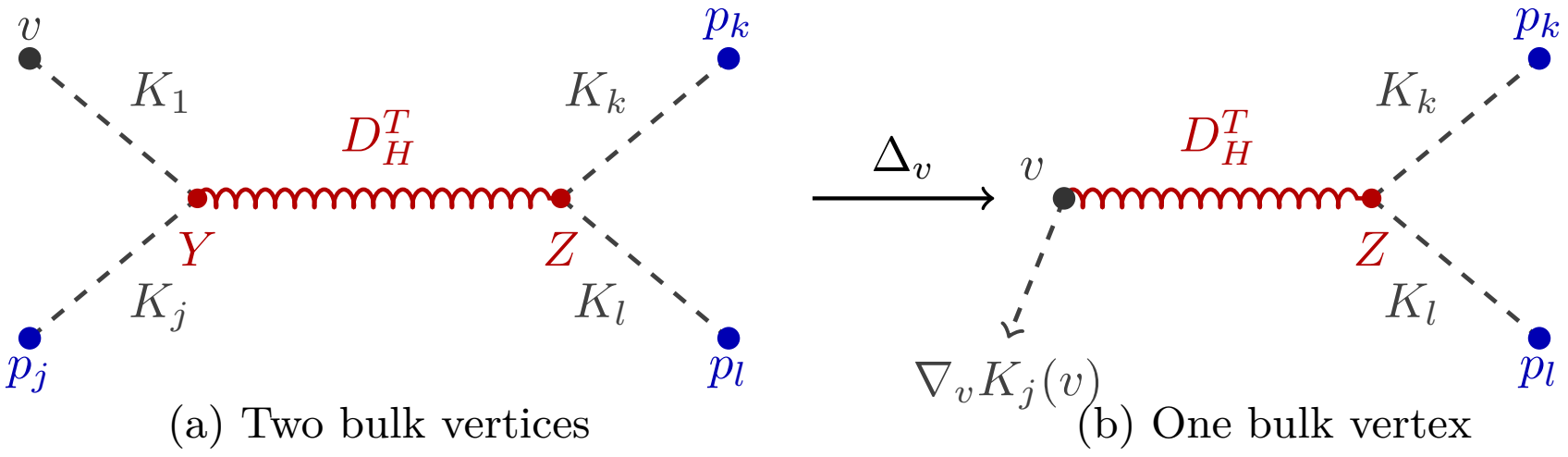
\begin{figure}[!htbp]
 \centering
 \begin{tikzpicture}[every node/.style={font=\small},
 scalar/.style={dashed,line width=.9pt,black!75},
 vector/.style={decorate,decoration={coil,aspect=.45,segment length=4pt,amplitude=1.8pt},red!70!black,line width=.85pt}]
 \begin{scope}
  \coordinate (Y) at (0,0); \coordinate (Z) at (2.6,0);
  \draw[scalar] (-1.2,1)--(Y) node[midway,above right=-1pt] {$K_1$};
  \draw[scalar] (-1.2,-1)--(Y) node[midway,below right=-1pt] {$K_j$};
  \draw[scalar] (Z)--(3.8,1) node[midway,above left=-1pt] {$K_k$};
  \draw[scalar] (Z)--(3.8,-1) node[midway,below left=-1pt] {$K_l$};
  \draw[vector] (Y)--(Z); \node[above=3pt,red!70!black] at (1.3,0) {$D^T_H$};
  \fill[black!80] (-1.2,1) circle (2.3pt) node[above] {$v$};
  \foreach \x/\y/\t/\pos in {-1.2/-1/j/below,3.8/1/k/above,3.8/-1/l/below}{\fill[blue!70!black] (\x,\y) circle (2.3pt) node[\pos] {$p_\t$};}
  \fill[red!70!black] (Y) circle (2pt) node[below=3pt] {$Y$};
  \fill[red!70!black] (Z) circle (2pt) node[below=3pt] {$Z$};
  \node[font=\footnotesize] at (1.3,-1.63) {(a) Two bulk vertices};
 \end{scope}
 \draw[->,thick] (4.4,0)--(5.7,0) node[midway,above] {$\Delta_v$};
 \begin{scope}[xshift=6.2cm]
  \coordinate (V) at (0,0);\coordinate (Z) at (2.2,0);
  \draw[vector] (V)--(Z); \node[above=3pt,red!70!black] at (1.1,0) {$D^T_H$};
  \draw[scalar] (Z)--(3.4,1) node[midway,above left=-1pt] {$K_k$};
  \draw[scalar] (Z)--(3.4,-1) node[midway,below left=-1pt] {$K_l$};
  \draw[scalar,->] (V)--(-.4,-1) node[below] {$\nabla_v K_j(v)$};
  \fill[black!80] (V) circle (2.3pt) node[above left] {$v$};
  \fill[red!70!black] (Z) circle (2pt) node[below=3pt] {$Z$};
  \fill[blue!70!black] (3.4,1) circle (2.3pt) node[above] {$p_k$};
  \fill[blue!70!black] (3.4,-1) circle (2.3pt) node[below] {$p_l$};
  \node[font=\footnotesize] at (1.5,-1.63) {(b) One bulk vertex};
 \end{scope}
 \end{tikzpicture}
 \caption{The $H$-diagram after continuation to $\Hh$. In (a), the massive line supplies a bulk-to-bulk scalar leg, while the three lightlike sources supply boundary-to-bulk static scalar potentials. In (b), the Laplacian collapses the massive leg, leaving the vector three-point integral and a local derivative at $v$. The static scalar potentials are logarithmic lightlike limits, not ordinary scalar AdS bulk-to-boundary kernels. Overall constants follow Eq.~\eqref{eq:lap_GammaH}.}
 \label{fig:H_hyperbolic}
\end{figure}

Since the color tensors are independent of $v$, applying $\Delta_v$ to Eq.~\eqref{eq:Gamma_H_MS} and substituting Eq.~\eqref{eq:H_collapse_physical} gives
\begin{equation}
 \begin{aligned}
 \Delta_v\Gamma_H^{(3)}
 &=-(16\pi^2)^3\sum_{(1j;kl)}Q_{(1j;kl)}\,\Delta_v H_{1j;kl}\\
 &=-128\sum_{(1j;kl)}Q_{(1j;kl)}\,
 \nabla_v K_j(v)\cdot A_{kl}(v),
 \end{aligned}
 \label{eq:lap_GammaH}
\end{equation}
where $-128=-2(16\pi^2)^3/(4\pi^2)^3$.
The contraction in Eq.~\eqref{eq:lap_GammaH} is local in $v$ (Fig.~\ref{fig:H_hyperbolic}). Although $\nabla_v K_j$ has a finite lightlike limit, the potential $A_{kl}$ generated by lines $k$ and $l$ may contain divergent terms. We keep the regulator until the contributions to $\Delta_v F$ have been combined.

\FloatBarrier

\begin{figure}[!htbp]
 \centering
 \begin{tikzpicture}[
  scale=.96, every node/.style={font=\small}, >=latex,
  massive/.style={double,double distance=1.3pt,line width=.85pt,black!85,->},
  massless/.style={line width=.9pt,blue!70!black,->},
  scalar/.style={dashed,line width=.85pt,black!75},
  rep/.style={dashed,line width=1.05pt,blue!70!black},
  vector/.style={decorate,decoration={coil,aspect=.45,segment length=4pt,amplitude=1.8pt},red!70!black,line width=.85pt}]
  \begin{scope}[xshift=5.15cm]
   \draw[massive] (0,0)--(0,2.65) node[above] {$1$};
   \draw[massless] (1.10,0)--(1.10,2.65) node[above] {$j$};
   \draw[massless] (2.20,0)--(2.20,2.65) node[above] {$k$};
   \draw[massless] (3.30,0)--(3.30,2.65) node[above] {$l$};
   \coordinate (Y) at (.55,.68); \coordinate (Z) at (2.75,1.97);
   \draw[scalar] (0,.68)--(1.10,.68);
   \draw[scalar] (2.20,1.97)--(3.30,1.97);
   \draw[vector] (Y)--(Z);
   \foreach \x/\y in {1.10/1.0025,2.20/1.6475}{
    \draw[white,line width=3.5pt] (\x,\y-.10)--(\x,\y+.10);
    \draw[blue!70!black,line width=.9pt] (\x,\y-.10)--(\x,\y+.10);}
   \foreach \x/\y in {0/.68,1.10/.68,2.20/1.97,3.30/1.97}{\fill[black!80] (\x,\y) circle (1.8pt);}
   \fill[red!70!black] (Y) circle (2.2pt) node[below=2pt] {$Y$};
   \fill[red!70!black] (Z) circle (2.2pt) node[above=2pt] {$Z$};
   \node[red!70!black,font=\footnotesize,above left] at (1.7,1.32) {$A_i$};
   \node[font=\footnotesize] at (1.65,-.36) {Distinct light rays};
  \end{scope}
  \foreach \off/\repidx/\otheridx/\panel in {0/k/l/a,10.30/l/k/b}{
   \begin{scope}[xshift=\off cm]
    \draw[massive] (0,0)--(0,2.65) node[above] {$1$};
    \draw[massless] (1.65,0)--(1.65,2.65) node[above] {$j=\repidx$};
    \draw[massless] (3.30,0)--(3.30,2.65) node[above] {$\otheridx$};
    \coordinate (Y) at (.825,.68); \coordinate (Z) at (2.475,1.97);
    \draw[scalar] (0,.68)--(Y);
    \draw[rep] (Y)--(1.65,.68);
    \draw[rep] (1.65,1.97)--(Z);
    \draw[scalar] (Z)--(3.30,1.97);
    \draw[vector] (Y)--(Z);
    \draw[white,line width=3.5pt] (1.65,1.225)--(1.65,1.425);
    \draw[blue!70!black,line width=.9pt] (1.65,1.225)--(1.65,1.425);
    \fill[black!85] (0,.68) circle (1.8pt);
    \fill[blue!70!black] (1.65,.68) circle (2pt);
    \fill[blue!70!black] (1.65,1.97) circle (2pt);
    \fill[blue!70!black] (3.30,1.97) circle (1.8pt);
    \fill[red!70!black] (Y) circle (2.2pt) node[below=2pt] {$Y$};
    \fill[red!70!black] (Z) circle (2.2pt) node[above=2pt] {$Z$};
    \node[red!70!black,font=\footnotesize,above left] at (1.40,1.31) {$A_i$};
    \node[font=\footnotesize] at (1.65,-.36) {(\panel) Coincident rays};
   \end{scope}}
  \draw[->,black!60,line width=.65pt] (-.70,0)--(-.70,2.65) node[above] {$\tau$};
  \draw[->,thick] (4.93,1.34)--(3.52,1.34) node[midway,above=3pt,font=\footnotesize] {$p_j\parallel p_k$};
  \draw[->,thick] (8.67,1.34)--(10.08,1.34) node[midway,above=3pt,font=\footnotesize] {$p_j\parallel p_l$};
 \end{tikzpicture}
 \caption{The distinct-light and repeated-light attachment classes of the transverse $H$-graph. The two repeated-light cases have $j=k$ or $j=l$; in both cases the pair $(k,l)$ remains distinct. The diagrams show the attachment structure, not a substitution for the regulated integrals.}
 \label{fig:H_repeated}
\end{figure}
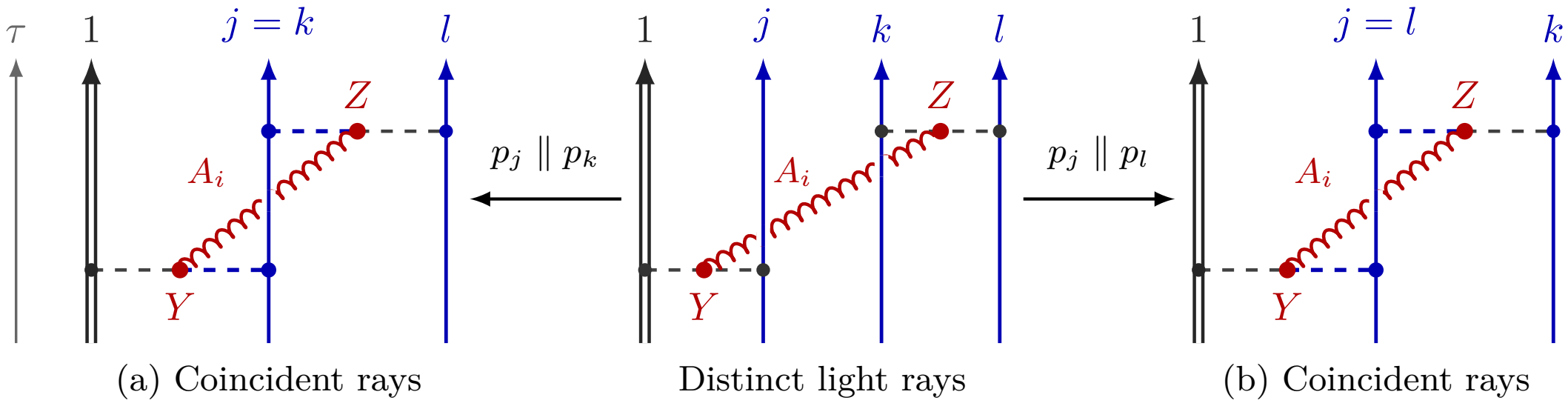

Equation~\eqref{eq:lap_GammaH} treats four distinct Wilson lines. An $H$-graph with two attachments to the massive line contributes only to three-line correlations (denoted $F_{h2}$ in Ref.~\cite{LiuSchalch}) or to dipole terms, leaving both four-line coefficients in Eq.~\eqref{eq:color} unchanged. When a lightlike line emits twice, color conservation can generate these four-line structures~\cite[Eqs.~(5) and~(8)]{LiuSchalch}. Graphs with no attachment to the massive line are independent of $v$. Since the free exchanges vanish by Eq.~\eqref{eq:exchangeVanishes}, the two classes in Fig.~\ref{fig:H_repeated} suffice to determine $\Delta_v F$.

\FloatBarrier
\subsection{Magnetic field and collinear factorization}
\label{sec:method1}

For the pairing $(14;23)$, Eq.~\eqref{eq:lap_GammaH} involves the
contraction $\nabla_v K_4\cdot A_{23}$. The two lightlike lines $2$
and $3$ define an axis of symmetry in $\Hh$, which makes their magnetic
field particularly simple to compute. A gradient added to $A_{23}$
leaves this field unchanged but can contribute to the contraction.
We shall see that collinear factorization fixes the contribution of
this gradient to the full source.

\paragraph{The magnetic field of two lightlike Wilson lines.}

Starting from the current $J_{kl}=G_k\nabla G_l-G_l\nabla G_k$ in
Eq.~\eqref{eq:H_two_currents}, we take its transverse projection on
$S^3$ and continue to $\Hh$ using Eq.~\eqref{eq:continuedCoulomb}.
In the lightlike limit we obtain (Appendix~\ref{app:transverseSources})
\begin{equation*}
 J^T_{kl}(X)=\log(-r_{kl}(X))\,\nabla_X
 \log\frac{p_k\cdot X}{p_l\cdot X},
 \qquad
 r_{kl}(X)=\frac{p_k\cdot p_l}{2(p_k\cdot X)(p_l\cdot X)} .
 \tag{3.12a}\label{eq:lightlikePairCurrentMain}
\end{equation*}
The continued Maxwell equations read
\begin{equation*}
 -\operatorname{curl}_H\mathbf B_H=J^T_{kl},
 \tag{3.12b}\label{eq:ampere_H}
\end{equation*}
\begin{equation*}
 \mathbf B_H=\lim_{\lambda\to0}\operatorname{curl}_H A_{kl}.
 \tag{3.12c}\label{eq:magnetic_H}
\end{equation*}

\begin{figure}[!htbp]
\centering
\begin{tikzpicture}[
  >=latex, line cap=round, line join=round,
  every node/.style={font=\small,inner sep=1.7pt},
  ax/.style={draw=black!78,line width=.65pt},
  jm/.style={draw=pairblue,line width=1.05pt},
  bm/.style={draw=pairred,line width=1.05pt},
  pt/.style={fill=black,draw=none},
  panel/.style={font=\footnotesize,anchor=base}]
 \definecolor{pairblue}{RGB}{31,86,165}
 \definecolor{pairred}{RGB}{189,48,46}
 \definecolor{pairteal}{RGB}{0,118,112}

 \begin{scope}
  \draw[black!53,line width=.62pt] (0,0) circle (1.36832);
  \draw[ax] (-1.36832,0)--(1.36832,0);
  \draw[ax,->] (.23,0)--(.88,0) node[midway,below=1pt] {$z$};
  \draw[draw=pairblue!46,line width=.62pt]
    (-1.36832,0) arc (150:30:1.58);
  \draw[jm,->] (0,.79) arc (90:57:1.58);
  \node[text=pairblue] at (1.40,1.05) {$J^T_{kl}$};
  \draw[ax] (0,0)--(0,.79) node[midway,left=2pt] {$\rho$};
  \draw[black!60,line width=.5pt] (.14,0)--(.14,.14)--(0,.14);
  \fill[pt] (0,0) circle (1.45pt) node[below left=1pt] {$O$};
  \fill[pt] (0,.79) circle (1.45pt) node[above=1pt] {$X$};
  \draw[pairblue,fill=white,line width=.85pt]
    (-1.36832,0) circle (1.85pt) node[left=3pt] {$p_k$};
  \draw[pairblue,fill=white,line width=.85pt]
    (1.36832,0) circle (1.85pt) node[right=3pt] {$p_l$};
  \node[panel] at (0,-1.95) {(a) Geodesic and current};
 \end{scope}

 \begin{scope}[xshift=5.02cm]
  \fill[pairblue!5] (0,0) ellipse [x radius=.84,y radius=1.37];
  \draw[ax] (-1.89,0)--(0,0);
  \draw[black!50,densely dashed,line width=.55pt] (0,0)--(.84,0);
  \draw[ax,->] (.84,0)--(1.79,0) node[right] {$z$};
  \draw[pairred!80,line width=.88pt,dash pattern=on 3pt off 2.3pt]
    (0,1.37) arc (90:270:.84 and 1.37);
  \draw[bm] (0,-1.37) arc (-90:90:.84 and 1.37);
  \draw[bm,->] (.84,0) arc (0:40:.84 and 1.37);
  \node[text=pairred] at (1.25,.92) {$\mathbf B_H$};
  \draw[jm,->] (-1.86,-.72)--(-.20,-.72);
  \draw[pairblue!60,line width=.75pt,densely dashed]
    (-.20,-.72)--(.715,-.72);
  \draw[jm,->] (.715,-.72)--(1.68,-.72);
  \node[text=pairblue] at (-1.49,-.40) {$J^T_{kl}$};
  \draw[ax] (0,0)--(0,1.37) node[midway,left=2pt] {$\rho$};
  \draw[black!55,densely dashed,line width=.52pt]
    (0,0)--({.84*cos(-25)},{1.37*sin(-25)});
  \draw[pairteal,->,line width=.72pt]
    ({.375*cos(-25)},{.61*sin(-25)}) arc (-25:90:.375 and .61);
  \node[text=pairteal] at (.54,.34) {$\varphi$};
  \fill[pt] (0,0) circle (1.45pt) node[below left=1pt] {$O$};
  \fill[pt] (0,1.37) circle (1.45pt) node[above=1pt] {$X$};
  \node[panel] at (0,-1.95) {(b) Transverse disk};
 \end{scope}

 \begin{scope}[xshift=10.04cm]
  \fill[pairred!15] (0,0) circle (1.45);
  \draw[pairred!65,line width=.65pt] (0,0) circle (1.45);
  \fill[pairblue!5] (0,0) circle (1.19);
  \draw[bm] (0,0) circle (1.19);
  \draw[bm,->] (2:1.19) arc (2:42:1.19);
  \draw[bm,->] (182:1.19) arc (182:222:1.19);
  \draw[ax] (0,0)--(0,1.19) node[midway,left=2pt] {$\rho$};
  \draw[black!55,densely dashed,line width=.52pt] (0,0)--(-25:1.19);
  \draw[pairteal,->,line width=.72pt] (-25:.51) arc (-25:90:.51);
  \node[text=pairteal] at (35:.765) {$\varphi$};
  \node[text=pairblue,fill=pairblue!5,inner sep=.15pt] at (0,0) {$\otimes$};
  \node[below left=1.3pt] at (0,0) {$O$};
  \fill[pt] (0,1.19) circle (1.45pt);
  \node[above=1pt] at (0,1.45) {$X$};
  \draw[black!78,line width=.55pt]
    (-44:1.32)--(1.40,-1.18)--(1.68,-1.18)
    node[right=0pt] {$\mathrm{d}\rho$};
  \fill[black!78] (-44:1.32) circle (1pt);
  \node[text=pairred] at (-1.66,1.00) {$\mathbf B_H$};
  \node[panel] at (0,-1.95) {(c) Amp\`ere loop};
 \end{scope}
\end{tikzpicture}
\caption{(a) The geodesic joining $p_k$ and $p_l$ defines the $z$-axis.
The blue curve through $X$ is a line of constant distance $\rho$ from this axis.
(b) The current crosses the disk of radius $\rho$ centered at $O$,
and the magnetic field is tangent to its boundary.
(c) Viewed along the positive $z$-axis ($\otimes$), the loop is
oriented counterclockwise. The shaded annulus has area
$2\pi\sinh\rho\,\mathrm{d}\rho$ to first order in $\mathrm{d}\rho$.}
\label{fig:pair_ampere}
\end{figure}
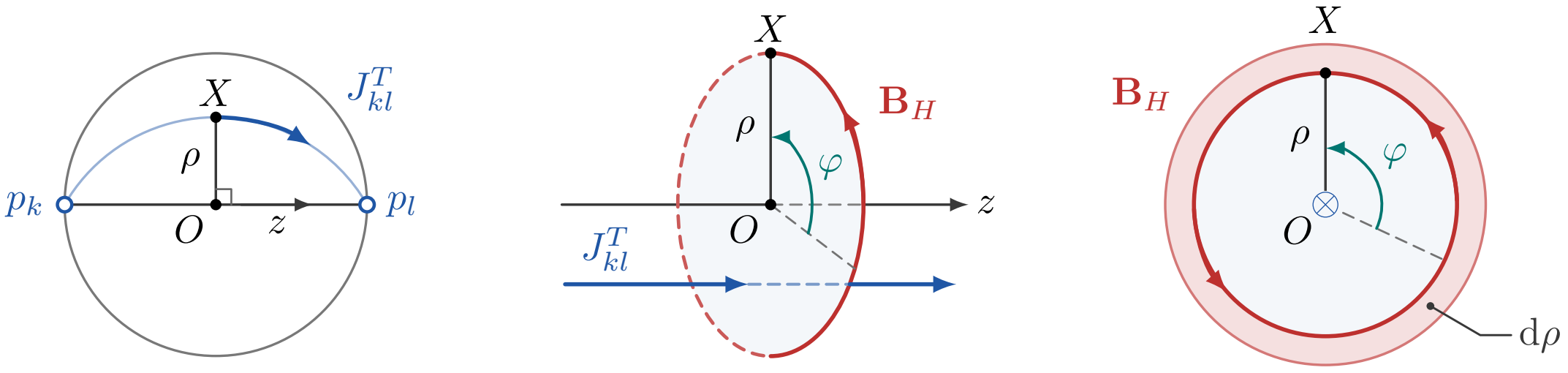

To apply Amp\`ere's law, consider a circular loop around the geodesic
joining $p_k$ and $p_l$ (Fig.~\ref{fig:pair_ampere}). We need the
current passing through the disk bounded by this loop.
In the rest frame of the center $O$ of the disk, the two lightlike
momenta are back-to-back. Choose the $z$-axis along $p_l$, so that
\[
 p_k=E_k(1,0,0,-1),\qquad p_l=E_l(1,0,0,1).
\]
Let $\sigma$ measure signed distance along the geodesic from $O$
towards $p_l$. At each $\sigma$, introduce polar coordinates
$(\rho,\varphi)$ in the plane perpendicular to the geodesic, with
$\rho$ the distance from the axis. In these coordinates,
\[
 \begin{aligned}
 X&=(\cosh\rho\cosh\sigma,\,\sinh\rho\cos\varphi,\,
      \sinh\rho\sin\varphi,\,\cosh\rho\sinh\sigma),\\
 \dd s_H^2&=\dd\rho^2+\cosh^2\rho\,\dd\sigma^2
                  +\sinh^2\rho\,\dd\varphi^2 .
 \end{aligned}
\]
The disk in Fig.~\ref{fig:pair_ampere}(b) lies at $\sigma=0$.
To evaluate the derivative normal to the disk in
Eq.~\eqref{eq:lightlikePairCurrentMain}, we keep $\sigma$ arbitrary.
Using
\[
 p_k\cdot X=E_k\cosh\rho\,e^\sigma,\qquad
 p_l\cdot X=E_l\cosh\rho\,e^{-\sigma},\qquad
 p_k\cdot p_l=2E_kE_l,
\]
we find
\[
 r\equiv r_{kl}(X)=\operatorname{sech}^2\rho,\qquad
 \log\frac{p_k\cdot X}{p_l\cdot X}
 =2\sigma+\log\frac{E_k}{E_l}.
\]
The metric gives $\nabla_X\sigma=\hat{\mathbf e}_\sigma/\cosh\rho$,
where $\hat{\mathbf e}_\sigma$ is the unit vector along increasing
$\sigma$. On the disk, $\hat{\mathbf e}_\sigma=\hat{\mathbf e}_z$,
so the current is normal to the disk and equals
\[
 \left.J^T_{kl}(X)\right|_{\sigma=0}
 =\left.2\log(-r)\,\nabla_X\sigma\right|_{\sigma=0}
 =\frac{2\log(-r)}{\cosh\rho}\,\hat{\mathbf e}_z .
\]

By symmetry the magnetic field circles the geodesic. We write
\[
 \mathbf B_H=f_H(\rho)\nabla\varphi,
\]
where $\varphi$ is the azimuthal angle in
Fig.~\ref{fig:pair_ampere}(b). Since a circle of radius $\rho$ has
circumference $2\pi\sinh\rho$ and
$\nabla\varphi=\hat{\mathbf e}_\varphi/\sinh\rho$, the circulation
around the loop is
$\oint_C \mathbf B_H\cdot\dd\boldsymbol\ell=2\pi f_H(\rho)$.

By Stokes' theorem, Amp\`ere's law~\eqref{eq:ampere_H}
takes the integral form
\[
 \oint_C\mathbf B_H\cdot\dd\boldsymbol\ell
 =-\int_D J^T_{kl}\cdot\hat{\mathbf n}\,\dd A,
\]
where $D$ is the disk bounded by $C$, with oriented normal
$\hat{\mathbf n}=-\hat{\mathbf e}_z$.

We now increase the radius of the loop from $\rho$ to
$\rho+\dd\rho$. The change in the circulation on the
left-hand side is
\[
 \dd\left(\oint_C\mathbf B_H\cdot\dd\boldsymbol\ell\right)
 =\dd\bigl(2\pi f_H(\rho)\bigr)
 =2\pi\,\dd f_H.
\]
On the right-hand side, the additional current passes
through the thin annulus shown in
Fig.~\ref{fig:pair_ampere}(c), giving
\[
 -\underbrace{\frac{2\log(-r)}{\cosh\rho}
 \hat{\mathbf e}_z}_{J^T_{kl}}
 \cdot
 \underbrace{(-\hat{\mathbf e}_z)}_{\hat{\mathbf n}}
 \underbrace{2\pi\sinh\rho\,\dd\rho}_{\dd A}
 =\frac{2\log(-r)}{\cosh\rho}\,
 2\pi\sinh\rho\,\dd\rho.
\]
Equating the two sides, we obtain
\[
 2\pi\,\dd f_H
 =\frac{2\log(-r)}{\cosh\rho}\,
 2\pi\sinh\rho\,\dd\rho.
\]
Using $\dd\log(-r)/\dd\rho=-2\tanh\rho$, we find
\[
 \frac{\dd f_H}{\dd\rho}
 =2\tanh\rho\log(-r)
 =-\frac12\frac{\dd}{\dd\rho}\log^2(-r),
\]
which integrates to
\[
 f_H(\rho)=-\frac12\log^2(-r)+C .
\]

The current density is finite on the axis, with no line current
concentrated there. The enclosed current therefore scales as the area
of a small disk, and the magnetic field vanishes linearly with its
radius (Appendix~\ref{app:finiteFlux}). Thus $f_H(0)=0$. On the axis
$r=1$, so $\log(-1)=i\pi$ on the outgoing branch fixes $C=-\pi^2/2$.
We obtain
\begin{equation}
 \boxed{\displaystyle
 \mathbf B_H=-\frac12\big[\log^2(-r)+\pi^2\big]\nabla\varphi .}
 \label{eq:physicalMagneticField}
\end{equation}

\paragraph{From the magnetic field to the Laplace source.}

We now return to Eq.~\eqref{eq:lap_GammaH}, which requires
the vector potential $A_{kl}$ through its contraction with
$\nabla_v K_j$. Recall from Eq.~\eqref{eq:magnetic_H} that
$\mathbf B_H=\lim_{\lambda\to0}\operatorname{curl}_H A_{kl}$.
Having determined the magnetic field, we can therefore
reconstruct the potential in the lightlike limit up to a gradient.

Since the magnetic field points in the azimuthal direction,
a simple choice for the vector potential is a field along
the current whose magnitude depends only on $\rho$. Indeed,
\[
 \operatorname{curl}_H\big[a(\rho)\nabla\sigma\big]
 =a'(\rho)\nabla\rho\times\nabla\sigma,
\]
which points in the $\varphi$ direction. Using
$r=\operatorname{sech}^2\rho$ and
$2\nabla\sigma=\nabla_X\log[(p_k\cdot X)/(p_l\cdot X)]$,
we thus write
\[
 A^{\rm part}_{kl}(X)=\frac14 S(r)\,\nabla_X
 \log\frac{p_k\cdot X}{p_l\cdot X}.
\]

Using $\dd r/\dd\rho=-2r\tanh\rho$ and
$\nabla\rho\times\nabla\sigma
=\hat{\mathbf e}_\varphi/\cosh\rho
=\tanh\rho\,\nabla\varphi$, we find
\[
 \operatorname{curl}_H A^{\rm part}_{kl}
 =-r(1-r)S'(r)\nabla\varphi .
\]
Comparison with Eq.~\eqref{eq:physicalMagneticField} gives
\[
 S'(r)=\frac{\log^2(-r)+\pi^2}{2r(1-r)} .
\]
Integration yields the weight-three function in Eq.~\eqref{eq:S}
up to an additive constant.

Since the magnetic field determines the vector potential
only up to a gradient, we write
\begin{equation}
 \boxed{\displaystyle
 A_{kl}(v)=\frac14 S(r_{kl})\,\nabla_v
 \log\frac{p_k\cdot v}{p_l\cdot v}
 +b_{kl}(v),\qquad
 \lim_{\lambda\to0}\operatorname{curl}_H b_{kl}=0 .}
 \label{eq:pair_potential}
\end{equation}
Both terms contribute to the Laplace source in
Eq.~\eqref{eq:lap_GammaH}. We first evaluate the
contribution of the particular solution.
Using
\[
 \nabla_v\log(p_i\cdot v)\cdot
 \nabla_v\log(p_j\cdot v)=1-2r_{ij},
\]
the pairing $(14;23)$ gives
\[
 \begin{aligned}
 \lim_{\lambda\to0}\nabla_v K_4\cdot A^{\rm part}_{23}
 &=\tfrac14 S(r_{23})\big[(1-2r_{24})-(1-2r_{34})\big]\\
 &=\tfrac12(r_{34}-r_{24})S(r_{23}).
 \end{aligned}
\]
The other two contractions follow by cyclically permuting
the lightlike labels $2\to3\to4\to2$. To extract the
contribution to $\Delta_v F$, we use the Jacobi identity
\[
 Q_{(14;23)}+Q_{(12;34)}+Q_{(13;42)}=0
\]
to express Eq.~\eqref{eq:lap_GammaH} in the color basis
of Eq.~\eqref{eq:color}. Applying Eq.~\eqref{eq:FG_relation}
then gives the relative weights $1:1:-2$ for the pairings
$(14;23)$, $(12;34)$ and $(13;42)$, respectively, with an
overall factor of $128/3$. Combining the three contributions, projecting Eq.~\eqref{eq:lap_GammaH} onto $F$ using
Eqs.~\eqref{eq:color} and~\eqref{eq:FG_relation}, and
summing over the three pairings, we obtain
\begin{equation}
 \left.\Delta_v F\right|_{A^{\rm part}}
 =\frac{64}{3}\big[
 (r_{34}-r_{24})S(r_{23})
 +(r_{24}-r_{23})S(r_{34})
 +2(r_{34}-r_{23})S(r_{24})\big].
 \label{eq:Jmix}
\end{equation}
\paragraph{Collinear factorization.}
Before taking the collinear limit, we verify that the combined remainder
$R \equiv \Delta_v F - \left.\Delta_v F\right|_{A^{\rm part}}$ from the
curl-free piece $b_{kl}$ in Eq.~\eqref{eq:pair_potential} and the
repeated-emission graphs (Fig.~\ref{fig:H_repeated}) takes the form
$f(r_{23}) + g(r_{34}) + h(r_{24})$. Since $A^{\rm part}_{kl}$ already accounts
for the $H$-diagram magnetic field of the pair $(k,l)$, the remainder
$b_{kl} = A_{kl} - A^{\rm part}_{kl}$ is curl-free on $\Hh$ and takes the
gradient form $b_{kl}(v) = \nabla_v \Phi(r_{kl}, s_k, s_l)$ up to $O(\lambda)$
terms, with $s_i = P_i \cdot v$ and $\Phi(r, s_k, s_l) = -\Phi(r, s_l, s_k)$
in the antisymmetric channel. After combining the three pairings in the color
basis of Eq.~\eqref{eq:color} with the repeated-emission graphs and taking
$\lambda \to 0$, lightlike rescaling invariance ($p_i \to \alpha_i p_i$ at
fixed $v$) forces all mixed cross-ratio dependence to cancel in
$R$\footnote{Using $\nabla_v r_{kl} = -r_{kl}(\nabla_v s_k/s_k + \nabla_v s_l/s_l)$,
$(\nabla_v s_j/s_j)\cdot(\nabla_v s_k/s_k) = 1 - 2r_{jk}$, and
$2(r_{jk}+r_{jl}-1)=-(1-2r_{jk})-(1-2r_{jl})$, contracting with the third leg
gives $\nabla_v K_j \cdot \nabla_v \Phi(r_{kl},s_k,s_l) = A_{kl}(1-2r_{jk}) + B_{kl}(1-2r_{jl})$,
where $A_{kl} = (s_k\partial_{s_k} - r_{kl}\partial_{r_{kl}})\Phi$ and
$B_{kl}(r,s_k,s_l) = -A_{kl}(r,s_l,s_k)$. Summing the three pairings with the
repeated-emission graphs (which depend on at most one cross-ratio), applying
$\partial_{r_{23}}\partial_{r_{34}}$ at fixed $(r_{24},s_2,s_3,s_4)$
annihilates all repeated-emission terms and the $(13;42)$ pairing, leaving a
linear combination of $\partial_{r_{23}} B_{23}(r_{23},s_2,s_3)$ and
$\partial_{r_{34}} A_{34}(r_{34},s_3,s_4)$. Because the finite combined
remainder $R(r_{23},r_{34},r_{24})$ is independent of $(s_2,s_3,s_4)$ under
lightlike rescalings, differentiating with respect to $s_2$ and $s_4$ together
with $k\leftrightarrow l$ antisymmetry forces $\partial_r A(r,s_k,s_l)$ to be
independent of $(s_k,s_l)$, which by antisymmetry fixes
$\partial_r A = \partial_r B = 0$. Hence
$\partial_{r_{23}}\partial_{r_{34}} R = 0$ (and similarly
$\partial_{r_{34}}\partial_{r_{24}} R = \partial_{r_{23}}\partial_{r_{24}} R = 0$),
so $R = f(r_{23}) + g(r_{34}) + h(r_{24})$.}.
The combined remainder therefore takes the form
$R(r_{23},r_{34},r_{24}) = f(r_{23}) + g(r_{34}) + h(r_{24})$.

Consider the limit $p_2\parallel p_3$, in which
$(r_{23},r_{34},r_{24})\to(0,r,r)$.
Collinear factorization implies that $F(0,r,r)$ is a constant
independent of the spectator directions~\cite{LiuSchalch}.
Since $\Delta_v$ acts only on the massive velocity $v$,
the power suppression of the subleading terms in the collinear
expansion is preserved under differentiation, provided their
coefficients are smooth in $v$. Hence
\begin{equation}
 \lim_{p_2\parallel p_3}\Delta_v F
 =\Delta_v\lim_{p_2\parallel p_3}F=0.
\end{equation}
On the other hand, taking the collinear limit along
$r_{34}=r_{24}=r$, Eq.~\eqref{eq:Jmix} gives
\[
 \left.\Delta_v F\right|_{A^{\rm part}}
 =64(r-r_{23})S(r)
 \longrightarrow 64rS(r).
\]
The combined contribution of $b_{kl}$ and the repeated
emissions must therefore approach $-64rS(r)$.
{Since each term in this contribution depends on only a single
cross-ratio $r_{ij}$} and is antisymmetric under $2\leftrightarrow4$, its
dependence on $r_{34}$ is fixed by this limit up to an
additive constant, while its dependence on $r_{23}$
follows by antisymmetry. We thus obtain
\begin{equation}
 \Delta_v F
 =\left.\Delta_v F\right|_{A^{\rm part}}
 +64\big[r_{23}S(r_{23})-r_{34}S(r_{34})\big].
 \label{eq:lowerSupport}
\end{equation}
Substituting Eq.~\eqref{eq:Jmix}, we arrive at
\begin{equation}
 \boxed{\begin{aligned}
 \Delta_v F=\frac{64}{3}\big[&
 (3r_{23}+r_{34}-r_{24})S(r_{23})\\
 &+(r_{24}-r_{23}-3r_{34})S(r_{34})\\
 &+2(r_{34}-r_{23})S(r_{24})\big].
 \end{aligned}}
 \label{eq:completion}
\end{equation}
This reproduces Eq.~\eqref{eq:source}.

\FloatBarrier

\section{Reconstructing the Three-Loop Quadrupole}
\label{sec:reconstruction}
\label{sec:symbol_reconstruction}

We now solve the Laplace equation~\eqref{eq:source} for the three-loop function $F$. We first determine its weight-five symbol using the differential equation and the known massless limit, and then use the full equation and boundary data to fix the terms involving zeta values that are invisible to the symbol.

\subsection{Rational parametrization and symbol alphabet}
\label{sec:rational_alphabet}

We use the rational parametrization of Refs.~\cite{GardiZhu,GardiEtAl}, in which the three cross-ratios are functions of $(x,z,\bar z)$, with $z$ and $\bar z$ treated as independent variables in general kinematics:
\begin{equation}
 N=x(x+z-\bar z),\qquad
 r_{23}=\frac{N}{(1-z)(1-\bar z)},\quad
 r_{34}=\frac{N}{z\bar z},\quad
 r_{24}=\frac{N}{z\bar z(1-z)(1-\bar z)}.
 \label{eq:chart}
\end{equation}
The massless limit is $x\to0$ at fixed $z,\bar z$: all three cross-ratios vanish, but their ratios remain finite. In these variables the Laplacian is
\begin{equation}
 \Delta_v=4N\left[\frac{x}{z-\bar z}
 (\partial_x^2-\partial_x\partial_z+\partial_x\partial_{\bar z})
 +\partial_z\partial_{\bar z}\right].
 \label{eq:lapchart}
\end{equation}
The corresponding gradient $\nabla_v$ acts on $v\in\Hh$ at fixed $p_2,p_3,p_4$; in coordinates $q^a=(x,z,\bar z)$, writing Eq.~\eqref{eq:lapchart} as $\Delta_v=g^{ab}\partial_a\partial_b$ gives $\nabla_v f\cdot\nabla_v k=g^{ab}(\partial_a f)(\partial_b k)$.\footnote{Explicitly, $(\nabla_v f)^a=g^{ab}\partial_b f$ with symmetric $g^{ab}=4N\begin{psmallmatrix} h & -h/2 & h/2 \\ -h/2 & 0 & 1/2 \\ h/2 & 1/2 & 0 \end{psmallmatrix}$ and $h=x/(z-\bar z)$. Setting $f=\log\ell_i$ and $k=\log\ell_j$ gives $B_{ij}$ in Eq.~\eqref{eq:AB}.}

For the bootstrap we take as input the known twelve-letter alphabet~\cite{GardiZhu,GardiEtAl} and the uniform weight five of $F$. We number the letters as follows:
\begin{align}
 (\ell_1,\ldots,\ell_{12})={}&
 (z,\bar z,1-z,1-\bar z,x,\bar z-z-x,x+z,\bar z-x,\nonumber\\[-2pt]
 &\hspace{12mm}1-z-x,1-\bar z+x,x+z-z\bar z,\bar z-x-z\bar z).
 \label{eq:alphabet}
\end{align}
On the Euclidean sheet the physical first entries are simply $r_{23},r_{34},r_{24}$. In the rational alphabet the same condition reads
\begin{equation}
\begin{aligned}
 V_{\rm first}&=\operatorname{span}_{\Q}\{\log r_{23},\log r_{34},\log r_{24}\}\\
 &=\operatorname{span}_{\Q}\{\log(z\bar z),\log[(1-z)(1-\bar z)],\log[-N]\}.
\end{aligned}
 \label{eq:first}
\end{equation}
Indeed, $z\bar z=r_{23}/r_{24}$, $(1-z)(1-\bar z)=r_{34}/r_{24}$ and $N=r_{23}r_{34}/r_{24}$, so the two sets of logarithms are related by an invertible linear transformation at symbol level. We use this alphabet also for the generalized polylogarithms (GPLs) at function level, allowing multiple zeta values (MZVs) in the completion.

\subsection{Determining the weight-five symbol}
\label{sec:diff_uniqueness}

The key observation is that applying the Laplacian to a pure weight-five function produces terms of both weights four and three, whereas the source contains only weight-three functions with rational prefactors. At symbol level the weight-four terms must therefore cancel, and the weight-three terms must reproduce the source.

Here $F$ is the antisymmetric quadrupole function defined in Eq.~\eqref{eq:FG_relation}, now expressed in the variables $(x,z,\bar z)$ of Eq.~\eqref{eq:chart}. Its differential and that of each weight-four coefficient take the form
\begin{equation}
 \dd F = \sum_{j=1}^{12} F^j\,\dd\log\ell_j,
 \qquad
 \dd F^j = \sum_{i=1}^{12} F^{ij}\,\dd\log\ell_i.
 \label{eq:last_entries}
\end{equation}
Here $F^j$ and $F^{ij}$ are the weight-four and weight-three coproduct components obtained by removing the last one or two letters of the symbol, respectively. Applying the product rule gives
\begin{equation}
 \Delta_v F = \sum_{j=1}^{12} A_j\,F^j + \sum_{i,j=1}^{12} B_{ij}\,F^{ij},
 \qquad
 A_j = \Delta_v\log\ell_j,
 \quad
 B_{ij} = \nabla_v\log\ell_i \cdot \nabla_v\log\ell_j.
 \label{eq:AB}
\end{equation}
The first term comes from differentiating $\nabla_v\log\ell_j$; the second from differentiating its coefficient $F^j$. We denote the corresponding operations on the symbol by $\mathcal A$ and $\mathcal B$. Thus a word ending in $\ell_j$ loses its last entry and is multiplied by $A_j$ under $\mathcal A$; a word ending in $\ell_i\otimes\ell_j$ loses these two entries and is multiplied by $B_{ij}$ under $\mathcal B$. The rational coefficients are kept outside the symbol tensors.

The source involves the one-variable function $S(r)$, whose symbol is
\begin{equation}
 \mathcal{S}_3\big(S(r)\big) = \mathcal{U}(r)
 \equiv r\otimes r\otimes r - r\otimes r\otimes(1-r).
 \label{eq:U}
\end{equation}
The differential equation at symbol level is therefore equivalent to the following two constraints:
\begin{equation}
 \mathcal{A}\,\mathcal{S}_5(F) = 0,
 \qquad
 \mathcal{B}\,\mathcal{S}_5(F) = \mathcal{J}_3,
 \label{eq:twolength}
\end{equation}
where $\mathcal{J}_3$ is obtained from $J_F$ by replacing $S(r)$ with $\mathcal{U}(r)$.

Direct evaluation of Eq.~\eqref{eq:lapchart} yields
\begin{equation}
 A_5 = -4 - \frac{4x}{z-\bar z},
 \qquad
 A_6 = \frac{4x}{z-\bar z},
 \qquad
 A_j = 0 \quad (j \neq 5, 6).
 \label{eq:Avalues}
\end{equation}
The weight-four equation is particularly simple: for each four-letter prefix, the coefficients of $1$ and $x/(z-\bar z)$ must vanish separately. Hence neither $\ell_5=x$ nor $\ell_6=\bar z-z-x$ can appear in the last entry of the weight-five symbol. They are still allowed at earlier entries. The weight-three equation then constrains the last two entries by matching to the known source.

The three independent first entries in Eq.~\eqref{eq:first} and the twelve-letter alphabet give $3\times12^4$ weight-five words before integrability is imposed. Requiring integrability in all four adjacent pairs of slots reduces the dimension to $642$, without imposing any permutation symmetry, as in Sec.~7.2 and Table~4 of Ref.~\cite{GardiEtAl}:
\[
 3\times12^4=62\,208
 \ \xrightarrow{\ \text{integrability}\ }\ 642.
\]
Eliminating forbidden last entries leaves $416$ coefficients. Matching the weight-three source fixes all but $40$ of them; the known massless limit fixes the rest. The number of free parameters at each step is
\begin{equation}
 642
 \ \xrightarrow{\ \mathcal{A}=0\ }\ 416
 \ \xrightarrow{\ \mathcal{B}=\mathcal{J}_3\ }\ 40
 \ \xrightarrow{\ \text{massless limit}\ }\ 0.
 \label{eq:chain}
\end{equation}

To implement the last step, take $x\to0$ at fixed generic $z,\bar z$. We retain a formal letter $X$ for $x$ to track possible logarithms of the mass regulator. In the order of Eq.~\eqref{eq:alphabet}, the twelve letters map to
\begin{equation}
\begin{aligned}
 (\ell_1,\ldots,\ell_{12})\ \longrightarrow\ {}&
 (z,\bar z,1-z,1-\bar z,X,\bar z-z,z,\bar z,\\[-2pt]
 &\quad 1-z,1-\bar z,z(1-\bar z),\bar z(1-z)).
\end{aligned}
 \label{eq:tangential_map}
\end{equation}
Several letters coincide in this limit, and products split into sums in each symbol slot. Thus the restriction involves only six letters,
$\{z,\bar z,1-z,1-\bar z,X,\bar z-z\}$.
All words containing $X$ or $\bar z-z$ must cancel in the matched symbol, leaving the standard four-letter massless alphabet $\{z,\bar z,1-z,1-\bar z\}$. We match to the known three-loop massless quadrupole~\cite{AlmelidEtAl,GardiEtAl}, which in the even representative $G$ reads
\begin{align}
 \lim_{x\to 0} G &= 16\bigg[
  \mathcal{H}\!\left(\frac{1}{\bar z},\frac{1}{z}\right)
  - \mathcal{H}\!\left(1-\frac{1}{z},1-\frac{1}{\bar z}\right)
  + \mathcal{H}\!\left(\frac{1}{1-z},\frac{1}{1-\bar z}\right)
  - \mathcal{H}\!\left(\frac{\bar z}{\bar z-1},\frac{z}{z-1}\right)
 \bigg],
 \label{eq:masslessData}\\
 \mathcal{H}(z,\bar z) &= \mathcal{L}_{10101}(z,\bar z)
 + 2\zeta_2\big[\mathcal{L}_{001}(z,\bar z) + \mathcal{L}_{100}(z,\bar z)\big],
 \nonumber
\end{align}
where $\mathcal L_w$ denotes a single-valued harmonic polylogarithm continued from its Euclidean slice, and the boundary value of $F$ follows from Eq.~\eqref{eq:FG_relation}. Matching the boundary symbol, including the terms involving $\log x$ (tracked by the formal letter $X$), gives $40$ independent constraints on the remaining $40$ coefficients. This fixes the weight-five symbol uniquely in the stated alphabet and first-entry space. The resulting symbol agrees with the explicit calculation of Ref.~\cite{GardiZhu}.

\subsection{Function-level reconstruction}
\label{sec:function_completion}

We have determined the weight-five symbol of $F$ in Sec.~\ref{sec:diff_uniqueness}. Let $F_5$ be a particular pure weight-five GPL function whose symbol is precisely this result, $\mathcal S_5(F_5)=\mathcal S_5(F)$. Such a representative can be obtained by integrating the symbol recursively, stripping off the last letter at each step and integrating against the corresponding $\dd\log\ell_j$, with a choice of integration constants. The choice of $F_5$ is not unique: within the GPL/MZV class, changing this representative amounts to shifting the beyond-symbol terms. We therefore write
\begin{equation}
 F=F_5+\zeta_2 f_3+\zeta_3 f_2+\zeta_4 f_1
       +c_5\zeta_5+c_{23}\zeta_2\zeta_3,
 \label{eq:function_filtration}
\end{equation}
where the $f_k$ are pure weight-$k$ GPL functions with constant rational coefficients, and $c_5,c_{23}$ are rational constants. Substituting Eq.~\eqref{eq:function_filtration} into the original Laplace equation~\eqref{eq:source} and moving the known contribution $\Delta_v F_5$ to the right gives
\begin{equation}
 \zeta_2\Delta_v f_3+\zeta_3\Delta_v f_2+\zeta_4\Delta_v f_1
 = J_F-\Delta_v F_5 .
 \label{eq:inhom_periods}
\end{equation}
The right-hand side is the part of the full source not reproduced by $F_5$. Equation~\eqref{eq:inhom_periods} requires the sum of the three lower-weight terms to supply precisely this difference; in particular it includes the $3\zeta_2$ term of $S(r)$ in Eq.~\eqref{eq:S}. The two pure constants in Eq.~\eqref{eq:function_filtration} do not enter the differential equation.

\paragraph{Fixing the beyond-symbol terms.}
Before imposing physical first entries, the unrestricted weight-three and weight-two symbol spaces in the twelve-letter alphabet have dimensions
\[
 12^3=1728\ \xrightarrow{\ \text{integrability}\ }\ 681,
 \qquad
 12^2=144\ \xrightarrow{\ \text{integrability}\ }\ 98.
\]
There are also $12$ weight-one logarithms and two weight-five MZV constant directions. Thus Eq.~\eqref{eq:function_filtration} contains $681+98+12+2=793$ parameters, in agreement with Ref.~\cite{GardiEtAl}. We assume a closed MZV filtration, with no additional weight-one periods.

The physical first-entry condition must also hold at function level, including the period-valued terms. To see why it is needed, consider adding
\begin{equation}
 \delta F=\kappa\zeta_4\big[\log(1-r_{23})-\log(1-r_{34})\big]
 \label{eq:off_divisor_counterexample}
\end{equation}
to $F$. This term obeys the permutation relations in Eq.~\eqref{eq:odd} and vanishes in the massless limit. Since $\Delta_v\log(1-r)=0$ away from $r=1$, it also satisfies the homogeneous Laplace equation there. Although its weight-five symbol vanishes, the logarithm has a nonzero discontinuity around $r=1$, an unphysical branch point on the principal sheet. This is excluded by the physical first-entry condition at the lower-weight layers.

We impose physical first entries, the full Laplace equation~\eqref{eq:inhom_periods}, and the known massless boundary. The successive numbers of free symbol coefficients are given in Table~\ref{tab:period_reduction}.

\begin{table}[!htbp]
 \centering
 \small
 \renewcommand{\arraystretch}{1.2}
 \setlength{\tabcolsep}{6pt}
 \begin{tabular}{lrrrrr}
  \toprule
  Period layer & Unrestricted & First entry & $\mathcal A=0$ & $\mathcal B=0$ & Massless limit ($x\to0$) \\
  \midrule
  $\zeta_2 f_3$ & $681$ & $41$ & $28$ & $8$ & $0$ \\
  $\zeta_3 f_2$ & $98$ & $11$ & $8$ & $4$ & $0$ \\
  $\zeta_4 f_1$ & $12$ & $3$ & $2$ & $2$ & $0$ \\
  \bottomrule
 \end{tabular}
 \caption{Remaining symbol parameters at each period layer. The $\mathcal A$ and $\mathcal B$ columns refer to the homogeneous coefficient matrices.}
 \label{tab:period_reduction}
\end{table}
\FloatBarrier

The massless limit fixes the remaining $8$, $4$ and $2$ directions at weights three, two and one, respectively. The additive constant $C=c_5\zeta_5+c_{23}\zeta_2\zeta_3$ is fixed by the full massless boundary; a nonzero constant shift is also forbidden by the antisymmetry in Eq.~\eqref{eq:odd}.
Thus the full Laplace equation, physical first entries and massless boundary uniquely determine $F$ within the stated pure GPL/MZV class.

\clearpage
\section{Extension to Multiple Massive Wilson Lines}
\label{sec:multi_mass}

\paragraph{One Laplacian for each massive line.}
Consider $n$ Wilson lines with arbitrary mass assignments. In the three-loop four-generator sector each connected term involves at most four distinct lines. For a massive line $I$, vary its unit velocity $v_I$ while holding the other directions fixed. Write $s_{JK}=v_J\cdot v_K$, with $v_J^2=1$ for a massive line and $v_J^2=0$ for a lightlike direction. Since $\partial s_{IJ}/\partial v_I^\mu=v_{J\mu}$, the chain rule applied to Eq.~\eqref{eq:ambient_D} gives
\begin{equation}
 \Delta_I=\sum_{J,K\ne I}(s_{IJ}s_{IK}-s_{JK})
 \frac{\partial^2}{\partial s_{IJ}\partial s_{IK}}
 +3\sum_{J\ne I}s_{IJ}\frac{\partial}{\partial s_{IJ}} ,
 \label{eq:multi_lap}
\end{equation}
where the double sum is over ordered pairs.

\paragraph{Compatibility of the sources.}
For a fixed color coefficient $F$, let $J_I=\Delta_I F$. Distinct massive velocities vary independently, so sources calculated on different lines must satisfy
\begin{equation}
 [\Delta_I,\Delta_J]=0
 \qquad\Longrightarrow\qquad
 \Delta_I J_J=\Delta_J J_I \qquad (I\ne J).
 \label{eq:multi_commute}
\end{equation}

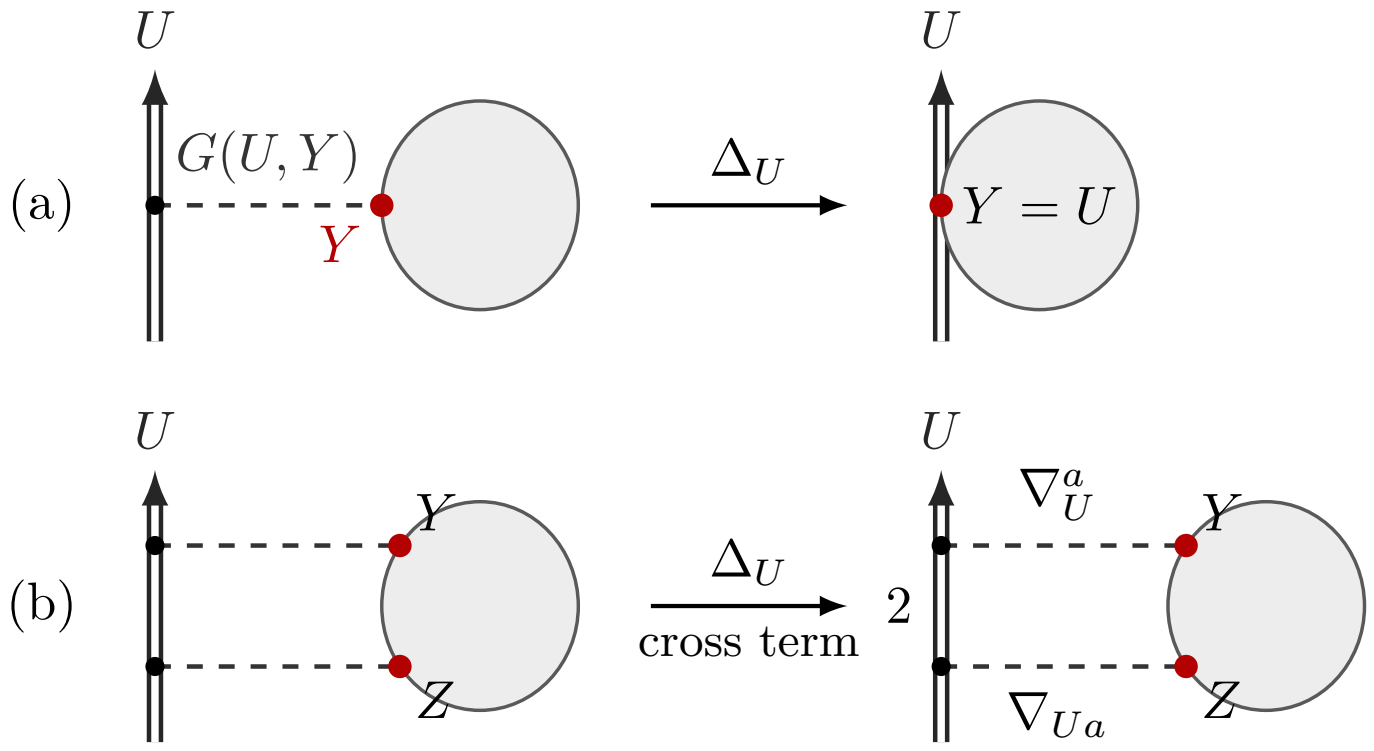
\begin{figure}[htbp]
\centering
\begin{tikzpicture}[>=latex,every node/.style={font=\small},
 heavy/.style={double,double distance=1.4pt,line width=.85pt,black!85,->},
 scalar/.style={dashed,line width=.85pt,black!80},
 rest/.style={draw=black!65,fill=black!7,line width=.65pt}]
 \foreach \dx/\dy in {0/0,5.2/0,0/-2.65,5.2/-2.65}{
   \begin{scope}[shift={(\dx,\dy)}]
    \draw[heavy] (0,-.9)--(0,.90) node[above] {$U$};
   \end{scope}}
 \node at (-.75,0) {(a)};
 \draw[rest] (2.15,0) ellipse (.65 and .69);
 \draw[scalar] (0,0)--(1.50,0) node[midway,above] {$G(U,Y)$};
 \fill (0,0) circle (1.8pt);
 \fill[red!70!black] (1.50,0) circle (2.2pt) node[below left] {$Y$};
 \draw[->,thick] (3.28,0)--(4.58,0) node[midway,above] {$\Delta_U$};
 \draw[rest] (5.85,0) ellipse (.65 and .69);
 \fill[red!70!black] (5.2,0) circle (2.2pt);
 \node at (5.85,0) {$Y=U$};
 \node at (-.75,-2.65) {(b)};
 \foreach \dx in {0,5.2}{
   \begin{scope}[shift={(\dx,-2.65)}]
    \draw[rest] (2.15,0) ellipse (.65 and .69);
    \foreach \lev/\name in {.40/Y,-.40/Z}{
      \draw[scalar] (0,\lev)--(1.62,\lev);
      \fill (0,\lev) circle (1.8pt);
      \fill[red!70!black] (1.62,\lev) circle (2.2pt);
    }
    \node[above right=-1pt] at (1.62,.40) {$Y$};
    \node[below right=-1pt] at (1.62,-.40) {$Z$};
   \end{scope}}
 \draw[->,thick] (3.28,-2.65)--(4.58,-2.65)
     node[midway,above] {$\Delta_U$} node[midway,below,font=\footnotesize] {cross term};
 \node at (4.92,-2.65) {$2$};
 \node[above=1pt] at (5.97,-2.25) {$\nabla_U^{a}$};
 \node[below=1pt] at (5.97,-3.05) {$\nabla_{U a}$};
\end{tikzpicture}
\caption{Attachments to the massive Wilson line $U$ (double arrow) at fixed radial times. Dashed lines are Coulomb propagators; the shaded region contains the rest of the transverse $H$-graph. (a) The Green equation fixes $Y=U$. (b) Only the cross term is shown: $2\nabla_U G(U,Y)\cdot\nabla_U G(U,Z)$. Both vertices remain integrated.}
\label{fig:multi_blob}
\end{figure}

\paragraph{Single and repeated attachments.}
If a massive line attaches only once to a transverse $H$-graph, Eq.~\eqref{eq:H_collapse} removes one vertex integral for any masses on the other legs. If the same line attaches twice, its Laplacian also differentiates the two legs once each, as shown in Fig.~\ref{fig:multi_blob}. One may then use the Laplacian on another massive line if it attaches only once; otherwise the cross term requires a separate evaluation.

\paragraph{Exchange contribution.}
At finite massive cusp angles the MS double commutators in Eq.~\eqref{eq:Gamma_ex} can survive and must be included in the corresponding color coefficient.

\subsection{Two massive lines and one lightlike line}
\label{sec:two_mass_example}

\begin{figure}[!htbp]
\centering
\begin{tikzpicture}[>=latex,every node/.style={font=\small},
 heavy/.style={double,double distance=1.4pt,line width=.85pt,black!85,->,
               preaction={draw=white,line width=5pt}},
 light/.style={line width=.95pt,blue!70!black,->,
               preaction={draw=white,line width=3.2pt}},
 scalar/.style={dashed,line width=.85pt,black!75},
 vector/.style={decorate,decoration={coil,aspect=.45,segment length=4pt,
                 amplitude=1.8pt},red!70!black,line width=.85pt}]
 \foreach \offset/\ypos/\leftline/\midline/\rightline/\leftkind/\midkind/\rightkind in
   {0/.57/V/U/p/heavy/heavy/light,
    3.80/0/V/U/p/heavy/heavy/light,
    7.45/.57/U/p/V/heavy/light/heavy}{
   \begin{scope}[xshift=\offset cm]
      \coordinate (y) at (\ypos,.60);
      \coordinate (z) at (1.72,1.78);
      \draw[vector] (y)--(z);
      \draw[\leftkind]  (0,0)--(0,2.40) node[above] {$\leftline$};
      \draw[\midkind]   (1.14,0)--(1.14,2.40) node[above] {$\midline$};
      \draw[\rightkind] (2.28,0)--(2.28,2.40) node[above] {$\rightline$};
      \draw[scalar] (0,.60)--(1.14,.60);
      \draw[scalar] (1.14,1.78)--(2.28,1.78);
      \foreach \xx/\yy in {0/.60,1.14/.60,1.14/1.78,2.28/1.78}
         \fill[black!85] (\xx,\yy) circle (1.8pt);
      \fill[red!70!black] (y) circle (2.2pt);
      \fill[red!70!black] (z) circle (2.2pt) node[above=2pt] {$Z$};
   \end{scope}}
 \node[below=2pt,red!70!black] at (.57,.60) {$Y$};
 \node[below left=1pt,red!70!black] at (3.80,.60) {$Y=V$};
 \node[below=2pt,font=\footnotesize] at (4.37,.60) {$\nabla K_U$};
 \node[below=2pt,red!70!black] at (8.02,.60) {$Y$};
 \draw[->,thick] (2.55,1.18)--(3.54,1.18) node[midway,above] {$\Delta_V$};
 \node[font=\footnotesize] at (1.14,-.35) {(a) Repeated $U$};
 \node[font=\footnotesize] at (4.94,-.35) {(b) Collapsed $V$ leg};
 \node[font=\footnotesize] at (8.59,-.35) {(c) Repeated $p$};
 \node at (4.86,3.19) {Three-line $H$-graphs (single-leg collapse)};
 \draw[black!50,line width=.45pt] (-.18,2.92)--(9.91,2.92);
 \begin{scope}[xshift=11.40cm]
   \draw[heavy] (0,0)--(0,2.40) node[above] {$V$};
   \draw[heavy] (1.62,0)--(1.62,2.40) node[above] {$U$};
   \coordinate (y2) at (.66,.60); \coordinate (z2) at (.96,1.78);
   \draw[scalar] (0,.60)--(1.62,.60);
   \draw[scalar] (0,1.78)--(1.62,1.78);
   \draw[vector] (y2)--(z2);
   \foreach \xx/\yy in {0/.60,1.62/.60,0/1.78,1.62/1.78}
      \fill[black!85] (\xx,\yy) circle (1.8pt);
   \fill[red!70!black] (y2) circle (2.2pt) node[below=2pt] {$Y$};
   \fill[red!70!black] (z2) circle (2.2pt) node[above=2pt] {$Z$};
   \node at (.81,3.19) {Two-line self-energy {$\Phi_{UV;UV}$}};
   \draw[black!50,line width=.45pt] (-.68,2.92)--(2.30,2.92);
   \node[font=\footnotesize] at (.81,-.35) {(d) Repeated pair $(U,V)$};
 \end{scope}
\end{tikzpicture}
\caption{Representative transverse $H$-graphs for two massive lines $U,V$ and one lightlike line $p$. (a) $U$ emits twice and $V$ once; exchanging $U \leftrightarrow V$ gives the partner diagram. (b) Acting with $\Delta_V$ on (a) pins $Y=V$. (c) When $p$ emits twice, either massive leg can be collapsed. (d) A two-line diagonal graph where both vertices couple to the same massive pair $(U,V)$.}
\label{fig:two_mass_collapse}
\end{figure}
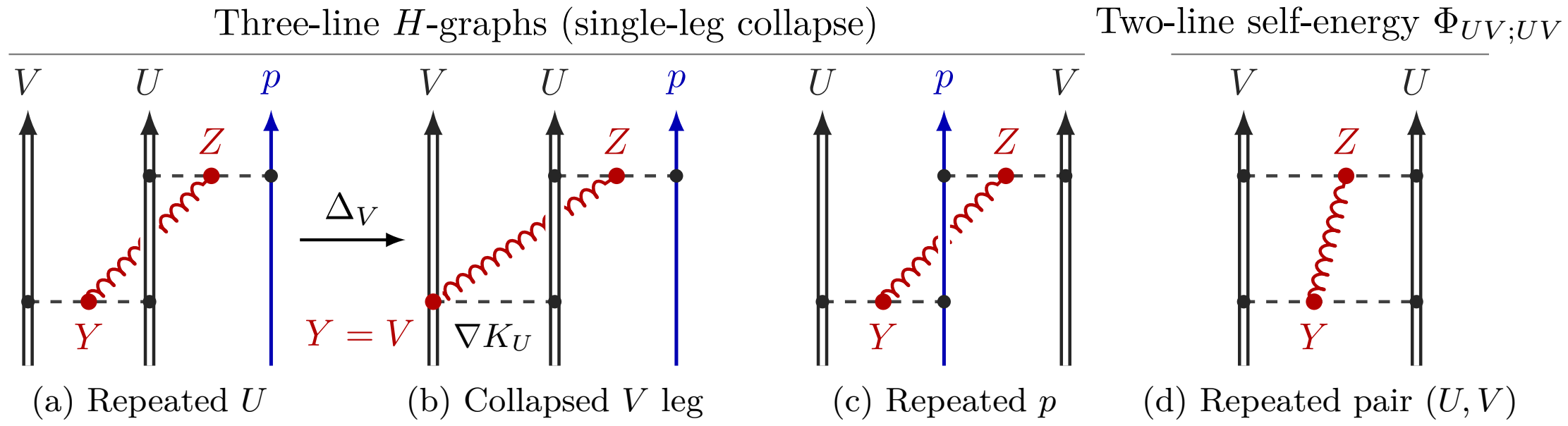

Consider two massive Wilson lines with unit velocities $U,V$ ($\cosh r = U\cdot V$) and one lightlike line along $p$, with $\ell = \log[(V\cdot p)/(U\cdot p)]$. For any connected transverse $H$-graph involving all three lines, distributing four emissions among $U,V,p$ forces attachment multiplicities $(2,1,1)$, so at least one massive line attaches only once. In Fig.~\ref{fig:two_mass_collapse}(a), $U$ emits twice while $V$ attaches only at $Y$; acting with $\Delta_V$ avoids the cross term and pins $Y=V$ [Fig.~\ref{fig:two_mass_collapse}(b)]. Writing $\Phi_{AB;CD} = -(4\pi^2)^3 H_{AB;CD}/2$ for the normalized current pairing of Eq.~\eqref{eq:H_two_currents}, we obtain on the all-outgoing branch
\begin{equation}
 \Delta_V \Phi_{UV;Up}
  = \nabla_V K_U(V) \cdot A_{Up}(V),
 \qquad K_U(V) = (r - i\pi)\coth r.
 \label{eq:two_mass_H_collapse}
\end{equation}
The right-hand side now requires the transverse field $A_{Up}(V)$ generated by one massive and one lightlike line. Repeating $V$ follows by exchanging $U\leftrightarrow V$, while when $p$ emits twice [Fig.~\ref{fig:two_mass_collapse}(c)], either $\Delta_U$ or $\Delta_V$ collapses a vertex, with compatibility ensured by Eq.~\eqref{eq:multi_commute}. Combined with finite-angle $S^3$ boundary data, all genuinely two-variable $(r,\ell)$ three-line $H$-graphs reduce via $\Hh$ Laplace equations.

In Fig.~\ref{fig:two_mass_collapse}(d), the lines $U,V$ generate the same
transverse current $J$ at both vertices [Eqs.~\eqref{eq:H_two_currents} and~\eqref{eq:angularProjector}].
A Laplacian on either line gives a cross term because that line attaches
at both $Y$ and $Z$. Integrating over $Z$ gives the vector potential $A$
at $Y$, whose curl is the magnetic field $\mathbf{B}_E = \operatorname{curl}_S A$. Since the transverse
propagator inverts the double curl, $\operatorname{curl}_S \mathbf{B}_E=J$.

In Eq.~\eqref{eq:two_mass_field_energy}, $J=(4\pi^2)^2P_TJ_{UV}$ is the
normalized transverse projection of the pair current in Eq.~\eqref{eq:H_two_currents}.
To obtain the pair energy {$\Phi_{UV;UV}$}, we evaluate the
integral on the unit $S^3$ and continue the angle between $U$ and $V$
to $-ir$ on the all-outgoing sheet:
\begin{equation}
 \begin{aligned}
 -8\pi^2 {\Phi_{UV;UV}}
 &=\int_{S^3}\dd\Omega_Y\,J^a(Y)\,
    \underbrace{\int_{S^3}\dd\Omega_Z\,
      D_{\perp,ab}(Y,Z)\,J^{b}(Z)}_{A_a(Y)}\\[2pt]
 &=\int_{S^3}\dd\Omega_Y\,(\operatorname{curl}_S \mathbf{B}_E)^a A_a
   =\int_{S^3}\dd\Omega_Y\,\mathbf{B}_E^a(\operatorname{curl}_S A)_a\\
 &=\int_{S^3}\dd\Omega_Y\, \mathbf{B}_E^a(Y)\mathbf{B}_{E,a}(Y).
 \end{aligned}
 \label{eq:two_mass_field_energy}
\end{equation}
In the middle line, integration by parts on the closed sphere moves the
curl from $\mathbf{B}_E$ to $A$ with a plus sign. Eqs.~\eqref{eq:pair_A_def} and~\eqref{eq:angularFieldEquation} determine $\mathbf{B}_E$ from $J$, and the integral can be expressed in generalized
polylogarithms for finite $r>0$. The same expression applies to the
pairs $(U,p)$ and $(V,p)$ with a lightlike regulator.
The complete assembly and analytic results for the three-loop two-massive--one-lightlike soft anomalous dimension will be presented in future work.

\FloatBarrier

\section{Conclusions and Outlook}
\label{sec:conclusions}

We have derived a differential-equation framework for soft anomalous dimensions directly from gauge-theory dynamics in radial coordinates. For the one-mass three-loop quadrupole, working in angular Coulomb gauge at finite Euclidean angles on $S^3$ and analytically continuing to hyperbolic space $\mathbb{H}^3$ yields an inhomogeneous hyperbolic Laplace equation, $\Delta_v F^{(3)} = J_F$ (Eq.~\eqref{eq:source}), driven solely by the single-variable weight-three function $S(r)$ in Eq.~\eqref{eq:S}. At symbol level, this equation reduces the $642$-dimensional integrable weight-five space in the twelve-letter alphabet~\cite{GardiZhu,GardiEtAl} to $40$ free parameters, all of which are fixed by the known three-loop massless limit~\cite{AlmelidDuhrGardi16,AlmelidEtAl}. At function level, the $3\zeta_2$ period in $S(r)$, fixed by regularity on the pair geodesic, enters the lower-weight differential equations, which, together with physical first entries and the massless boundary, determine the remaining freedom layer by layer within the pure GPL/MZV class.

Physically, the Laplace equation reflects the identification of semi-infinite Wilson lines with static color charges in $\mathbb{H}^3$~\cite{BelitskyGorskyKorchemsky03,ChienEtAl}: acting with the Laplace--Beltrami operator in a massive velocity collapses a scalar propagator attached to that line, reducing multi-parton non-Abelian interactions to static-field problems. Unlike traditional differential equations for individual master integrals~\cite{Remiddi97,GehrmannRemiddi00,Henn13,HennMilloyYan24}, the operator acts directly on the renormalized soft anomalous dimension. In bootstrap applications, pairing these last-two-entry differential constraints with first-entry and discontinuity conditions~\cite{Duhr12,AbreuBrittoDuhrGardi14,BourjailyEtAl21,GardiEtAl} should reduce the need for explicit Feynman integral evaluations at higher loop orders and with additional massive legs.

The framework extends naturally to configurations with multiple massive Wilson lines, where each massive velocity carries its own hyperbolic Laplacian and the operators mutually commute, $[\Delta_I, \Delta_J] = 0$ (Eq.~\eqref{eq:multi_commute}). For the two-massive--one-lightlike (2m1l) configuration in Sec.~\ref{sec:multi_mass}, we showed that every three-line transverse $H$-graph admits a single-leg collapse (Eq.~\eqref{eq:two_mass_H_collapse}) governed by the compatibility condition~\eqref{eq:multi_commute}, while the two-line diagonal self-energy reduces directly to the magnetostatic field energy on $S^3$ (Eq.~\eqref{eq:two_mass_field_energy}). At finite massive cusp angles, the MS double commutators in Eq.~\eqref{eq:Gamma_ex}~\cite{GardiSmillieWhite11,GardiWebs,FalcioniEtAl14} also survive and must be retained. Completing the full 2m1l three-loop soft anomalous dimension requires evaluating the mixed massive--lightlike pair fields, assembling the $H$-graph and Gaussian/MS sectors in a common regulator and color basis, and incorporating the three-loop tripole contribution~\cite{GardiEtAl}. Extending these hyperbolic differential equations to multi-mass kinematics beyond polylogarithms---including elliptic sectors~\cite{HennMilloyYan24,BroedelEtAlSunrise18}---and to four-loop soft anomalous dimensions~\cite{BecherNeubert20,HennKorchemskyMistlberger20,VonManteuffelPanzerSchabinger20} remains an open problem for future work.

\acknowledgments
\addcontentsline{toc}{section}{Acknowledgments}

We thank Jiahao Liu for inspiring discussions. We used ChatGPT to assist with parts of the analysis and with manuscript preparation. We take responsibility for the scientific content of this work.
This work was supported by the National Natural Science Foundation
of China (Grant Nos.~12225510 and 12447101) and by the New Cornerstone
Science Foundation.

\clearpage
\begingroup

\appendix
\setlength{\abovedisplayskip}{8pt plus 2pt minus 3pt}
\setlength{\belowdisplayskip}{\abovedisplayskip}

\section{Finite-angle kernels and three-loop subtraction}
\label{app:static}

\subsection{Coulomb kernel and free exchanges}
\label{app:finiteKernel}\label{app:pair}
\label{app:exchangeMS}\label{app:exchangeLimit}

\paragraph{Finite-angle Coulomb kernel and Feynman prescription.}

On the ball of radius $R=e^T$ we impose tangential Dirichlet data $A_i(T)=0$ and require gauge transformations to equal the identity at the outer boundary. We subtract local UV divergences at the outer endpoints separately from the divergence at the common origin~\cite{BrandtNeriSato}. For two directions with $U\cdot V=\cos\theta$ and $0<\theta\le\pi$, the mean-zero Green function in Eq.~\eqref{eq:coulomb_prop} is
\begin{equation}
 G_\epsilon(\theta)=\frac{\Gamma(1-\epsilon)}{4\pi^{2-\epsilon}}
 \int_0^1\frac{\dd t}{t}\,(1+t^{2-2\epsilon})
 \left[\frac{1}{(1-2t\cos\theta+t^2)^{1-\epsilon}}-1\right].
 \label{eq:sphereCoulombKernel}
\end{equation}
To see the normalization, set $\nu=1-\epsilon$. The Gegenbauer expansion of the term in brackets starts at $l=1$, so its spherical average vanishes. The $t$ integral weights each $C_l^\nu(\cos\theta)$ by $1/l+1/(l+2\nu)$. Including the prefactor $1/[2\nu\,\operatorname{Vol}(S^{2\nu+1})]$ and using the addition theorem gives the inverse eigenvalue $1/[l(l+2\nu)]$ on the $l$th harmonic. In four dimensions the integral reduces to
\[
 G_0(\theta)=\frac{(\pi-\theta)\cot\theta-\tfrac12}{4\pi^2},
\]
with the endpoint at $\theta=\pi$ understood by continuity. We write $q(\theta)=4\pi^2G_0(\theta)$.

The Feynman prescription fixes the continuation of this kernel. For a future timelike ray $w$ of mass $m$ and a future timelike point $X$, put $z=w\cdot X$ and $D=\sqrt{z^2-m^2 X^2}$. The integral along the ray gives
\begin{equation*}
 -z\int_0^\infty\frac{\dd t}{m^2t^2-2zt+X^2-i0}
 =\frac{z}{D}\left[\log\frac{z+D}{m\sqrt{X^2}}-i\pi\right]
 =(\chi-i\pi)\coth\chi ,
 \tag{A.1a}\label{eq:physicalRayBranch}
\end{equation*}
where $\cosh\chi=z/(m\sqrt{X^2})$. Both roots lie on the integration ray and contribute to the imaginary part. This selects $\theta=-i\chi$, for which $q(-i\chi)=-(\chi-i\pi)\coth\chi-1/2$.

\paragraph{MS subtraction of free exchanges.}

Write Eq.~\eqref{eq:WexExpansion} as $W_{\rm ex}=\exp(a_s X)$ and set $Z_0=1$. With $\operatorname{Pole}$ extracting the negative powers of $\epsilon$, the condition that $W_{\rm ex}Z_{\rm ex}$ be finite gives
\[
 Z_n=-\operatorname{Pole}\!\left(\sum_{k=1}^{n}\frac{X^k}{k!}\,Z_{n-k}\right),
 \qquad
 Z_1=-\frac{\mathsf A}{\epsilon},\qquad
 Z_2=\frac{\mathsf A^2}{2\epsilon^2}
       -\frac{[\mathsf A,\mathsf B]}{2\epsilon}.
\]
At three loops, the coefficient of $1/\epsilon$ in $Z_3$ is
\begin{equation}
 \begin{aligned}
 \operatorname*{Res}_{\epsilon=0} Z_3
 &=-\operatorname*{Res}_{\epsilon=0}
   \left(\frac{X^3}{6}+\frac{X^2}{2}Z_1+XZ_2\right)\\
 &=\tfrac16\bigl([\mathsf B,[\mathsf A,\mathsf B]]
                 -[\mathsf A,[\mathsf A,\mathsf C]]\bigr).
 \end{aligned}
 \label{eq:MSrecursion}
\end{equation}
The factor of six in Eq.~\eqref{eq:Gamma_ex} follows from Eq.~\eqref{eq:wilson_setup}, since $\dd a_s/\dd\log\mu=-2\epsilon a_s+O(a_s^2)$. The running-coupling term proportional to $b_0[\mathsf A,\mathsf C]$ in the general three-loop formula~\cite[Eq.~(1.15c)]{GardiWebs} has at most three generators. The four-generator result is invariant under a change of radial cutoff, $\mathsf B\mapsto\mathsf B+t\mathsf A$ and $\mathsf C\mapsto\mathsf C+t\mathsf B+\tfrac12t^2\mathsf A$.

\paragraph{Large-angle limit.}

We justify the large-angle expansion used in Eq.~\eqref{eq:exchangeKernelLimit}, including the two $\epsilon$-derivatives required by Eq.~\eqref{eq:ABCcoefficients}. Away from the source, continuing Eq.~\eqref{eq:coulomb_prop} to the all-outgoing branch $\theta=-i\beta$ gives
\begin{equation}
 \left[\frac{\dd^2}{\dd\beta^2}+(2-2\epsilon)\coth\beta\,
 \frac{\dd}{\dd\beta}\right]G_\epsilon(-i\beta)
 =-\frac{\pi^\epsilon\Gamma(2-\epsilon)}{2\pi^2}.
 \label{eq:CoulombODE}
\end{equation}
Setting $\coth\beta$ to one fixes the asymptotic slope. After subtracting the linear term, the source is proportional to $\coth\beta-1=O(e^{-2\beta})$. Using the integrating factor $(\sinh\beta)^{2-2\epsilon}$ gives the expansion below, uniformly for $|\epsilon|\leq\delta<1/2$. The bound on the remainder survives $\beta$-differentiation by Eq.~\eqref{eq:CoulombODE} and the two $\epsilon$-derivatives at zero by Cauchy's estimate.
\begin{equation}
 G_\epsilon(-i\beta)=-\frac{\pi^\epsilon\Gamma(1-\epsilon)}{4\pi^2}\,\beta
 +\text{const}(\epsilon)
 +O\!\left((1+\beta)e^{-(2-2\delta)\beta}\right).
 \label{eq:commonMatrix}
\end{equation}

\subsection{The transverse gluon in the \texorpdfstring{$H$}{H}-graph}
\label{app:radialTimeIntegrals}\label{app:transverseSources}
\setlength{\abovedisplayskip}{5pt plus 1pt minus 2pt}
\setlength{\belowdisplayskip}{\abovedisplayskip}

\paragraph{Transverse projection.}
In Coulomb gauge the mixed term in Eq.~\eqref{eq:YM_radial} vanishes after integration by parts,
$\int\dd\Omega\,\partial_\tau A^i\nabla_i\phi=-\int\dd\Omega\,\phi\,\partial_\tau(\nabla^i A_i)=0$.
Coupling a source $J_i$ with the same measure as the cubic vertex, we obtain
\begin{subequations}
\label{eq:angularVariation}
\begin{equation}
 S_A^{(2)}[J]=\int_{-\infty}^T\dd\tau\,e^{-2\epsilon\tau}
 \int_{S^{3-2\epsilon}}\dd\Omega\,
 \left[\tfrac12(\partial_\tau A_i)^2+\tfrac14 F_{ij}F^{ij}-A^iJ_i\right],
 \label{eq:spatialQuadratic}
\end{equation}
where $F_{ij}$ is kept to linear order. Varying $A_i$ and integrating by parts yields
\begin{equation}
 \delta S_A^{(2)}=\int_{-\infty}^T\dd\tau\,e^{-2\epsilon\tau}\int\dd\Omega\,\delta A^i
 \left[(-\partial_\tau^2+2\epsilon\partial_\tau)A_i-\nabla^j F_{ji}-J_i\right].
 \label{eq:spatialVariation}
\end{equation}
Using $[\nabla_j,\nabla_i]A^j=R_{ij}A^j$ and $\nabla_j A^j=0$, we find
\begin{equation}
 -\nabla^j F_{ji}=-\nabla_S^2 A_i+\nabla_i(\nabla_j A^j)+R_{ij}A^j
 =(-\nabla_S^2+2-2\epsilon)A_i .
 \label{eq:angularRicci}
\end{equation}
The kinetic operator preserves transversality since $\nabla^i\nabla^j F_{ji}=0$.
Write $J=P_TJ+\nabla\chi$ with $\nabla\cdot(P_TJ)=0$. The allowed variations obey
$\int\dd\Omega\,\delta A^i\nabla_i\chi=-\int\dd\Omega\,\chi\nabla_i\delta A^i=0$, so
\begin{equation}
 (-\partial_\tau^2+2\epsilon\partial_\tau-\nabla_S^2+2-2\epsilon)A=P_TJ .
 \label{eq:angularFieldEquation}
\end{equation}
Taking the divergence of the source decomposition and using Eq.~\eqref{eq:coulomb_prop} gives
\begin{equation}
 \Delta_S\chi=\nabla\cdot J,\qquad
 \chi(Y)=-\int\dd\Omega_Z\,G_\epsilon(Y,Z)\,\nabla_Z\cdot J(Z).
 \label{eq:longitudinalScalar}
\end{equation}
The constant mode drops out since $\int\dd\Omega\,\nabla\cdot J=0$.
Integrating by parts in $Z$ gives
\begin{equation}
 (P_T)_{ab}(Y,Z)=g_{ab}\delta_{S^{3-2\epsilon}}(Y,Z)
 -\nabla_a^Y\nabla_b^Z G_\epsilon(Y,Z).
 \label{eq:angularProjector}
\end{equation}
\end{subequations}

\paragraph{Radial time integrals.}
For a transverse vector harmonic of degree $\ell\geq1$, the spatial eigenvalue in Eq.~\eqref{eq:angularFieldEquation} is $(\ell+1)(\ell+1-2\epsilon)$~\cite[Eqs.~(2.13), (2.33)]{SphereVectors}.
The radial propagator for this mode inverts the quadratic form in Eq.~\eqref{eq:spatialQuadratic},
\begin{subequations}
\label{eq:radialReduction}
\begin{equation}
 \left[-\partial_\tau^2+2\epsilon\partial_\tau+(\ell+1)(\ell+1-2\epsilon)\right]D_\ell(\tau,\tau')
 =e^{2\epsilon\tau}\delta(\tau-\tau').
 \label{eq:radialModeEquation}
\end{equation}
Factoring out $e^{\epsilon(\tau+\tau')}$ leaves the operator $-\partial_\tau^2+\omega_\ell^2$ with $\omega_\ell=\ell+1-\epsilon$.
Subtracting the image at $2T-\tau'$ enforces $A_i(T)=0$ and gives
\begin{equation}
 D_\ell(\tau,\tau')=
 e^{\epsilon(\tau+\tau')}
 \frac{e^{-\omega_\ell|\tau-\tau'|}-e^{-\omega_\ell(2T-\tau-\tau')}}{2\omega_\ell}.
 \label{eq:radialPropagator}
\end{equation}
At each vertex the measure and the two Coulomb lines give $e^{-2\epsilon\tau}e^{4\epsilon\tau}=e^{2\epsilon\tau}$.
Setting $s=T-\max(\tau,\tau')$ and $t=|\tau-\tau'|$, we sum the two orderings~\cite[Eq.~(105)]{MeiMo},
\begin{equation}
 \begin{aligned}
 &\int_{-\infty}^T\dd\tau\int_{-\infty}^T\dd\tau'\,
     e^{2\epsilon\tau}D_\ell(\tau,\tau')e^{2\epsilon\tau'}\\
 &\quad=\frac{e^{6\epsilon T}}{\omega_\ell}
   \int_0^\infty\dd s\, e^{-6\epsilon s}(1-e^{-2\omega_\ell s})
   \int_0^\infty\dd t\,e^{-(\omega_\ell+3\epsilon)t}\\
 &\quad=\frac{e^{6\epsilon T}}{6\epsilon\,(\omega_\ell+3\epsilon)^2}
 =\frac{1}{6\epsilon}\,\frac{1}{(\ell+1)^2}+O(1).
 \end{aligned}
 \label{eq:radialIntegrals}
\end{equation}
The pole in Eq.~\eqref{eq:H_pole_main} comes from $s\to\infty$, where the image drops out.
In the residue the relative-time integral selects zero frequency, so Eq.~\eqref{eq:angularFieldEquation} reduces to $D_\perp=(-\nabla_S^2+2)^{-1}P_T$ on $S^3$. The two Green functions in Eq.~\eqref{eq:H_two_currents} therefore obey
\begin{align}
 -\Delta_{S,Y}G_0(Y,Z)&=\delta_{S^3}(Y,Z)-\frac{1}{2\pi^2},
 \label{eq:staticScalarGreen}\\
 (-\nabla_{S,Y}^2+2)D_{\perp,ab}(Y,Z)
 &=g_{ab}\delta_{S^3}(Y,Z)-\nabla_a^Y\nabla_b^Z G_0(Y,Z).
 \label{eq:staticVectorGreen}
\end{align}
\end{subequations}
The gauge condition gives $\nabla_Y^a D_{\perp,ab}=0$. At the other end, $\nabla_Z^b D_{\perp,ab}=0$ follows because $P_T$ annihilates gradient sources.

\paragraph{Transverse current on the sphere.}
We start with the current at the vertex $Z$ in Eq.~\eqref{eq:H_two_currents},
\[
 J_{kl}(Z)=G_k(Z)\nabla_ZG_l(Z)-G_l(Z)\nabla_ZG_k(Z),
 \qquad G_k(Z)=G_0(U_k,Z).
\]
Only its transverse part couples to the spatial gluon. At $\epsilon=0$,
Eq.~\eqref{eq:coulomb_prop} gives $\Delta_S G_k=1/(2\pi^2)-\delta_{U_k}$ and hence
\[
 \nabla_Z\cdot J_{kl}
 =G_k\Delta_S G_l-G_l\Delta_S G_k
 =G_0(U_k,U_l)(\delta_{U_k}-\delta_{U_l})+\frac{G_k-G_l}{2\pi^2}.
\]
At $Z=U_l$, the potential of line $k$ is $G_0(U_k,U_l)$.
Interchanging $k$ and $l$ gives the same value. Subtracting this constant
from both potentials cancels the two point sources in the divergence.

The remaining term comes from the uniform background in Eq.~\eqref{eq:coulomb_prop}.
To cancel it, let $\theta_k$ and $\theta_l$ be the distances from $Z$ to
$U_k$ and $U_l$. The explicit Green function in Appendix~\ref{app:finiteKernel} gives
\[
 \Delta_S\frac{(\pi-\theta_k)^2}{2}
 =1-2(\pi-\theta_k)\cot\theta_k=-8\pi^2G_k .
\]
Using the same identity for line $l$, we obtain
\begin{subequations}
\begin{equation}
 \begin{aligned}
 (P_TJ_{kl})(Z)
 ={}&[G_k(Z)-G_0(U_k,U_l)]\,\nabla_Z G_l(Z)\\
 &-[G_l(Z)-G_0(U_k,U_l)]\,\nabla_Z G_k(Z)\\
 &+\frac{1}{2(4\pi^2)^2}\nabla_Z\big[(\pi-\theta_k)^2-(\pi-\theta_l)^2\big].
 \end{aligned}
 \label{eq:sphericalPairCurrent}
\end{equation}
This projection is unique. Any further gradient $\nabla_Z\chi$ would require
$\Delta_S\chi=0$, and every regular harmonic function on $S^3$ is constant.
The singularities of the projected current are integrable, and the boundary
terms arising from integration by parts in Eqs.~\eqref{eq:H_integral}
and~\eqref{eq:H_collapse} vanish.

\paragraph{Continuation to $\Hh$.}
The vertex $Z$ continues to $X\in\Hh$ and the charges $U_k,U_l$ to the unit
velocities $v_k,v_l$. The three angles continue as $\theta\to-i\beta$, with
\[
 \cosh\beta_k=v_k\cdot X,\qquad \cosh\beta_l=v_l\cdot X,\qquad
 \cosh\beta_{kl}=v_k\cdot v_l .
\]
By Eq.~\eqref{eq:continuedCoulomb}, $4\pi^2G_0(-i\beta)=-K(\beta)-1/2$,
where $K(\beta)=(\beta-i\pi)\coth\beta$. The constant cancels in both
potential differences, and $(\pi-\theta)^2\to-(\beta-i\pi)^2$.
Continuing the covariant components of Eq.~\eqref{eq:sphericalPairCurrent}
and stripping off the two factors of $1/(4\pi^2)$ as in Sec.~\ref{sec:physicalH},
we find
\begin{equation}
 \begin{aligned}
 J^T_{kl}(X)
 ={}&[K_k(X)-K(\beta_{kl})]\,\nabla_X K_l(X)\\
 &-[K_l(X)-K(\beta_{kl})]\,\nabla_X K_k(X)\\
 &-\tfrac12\nabla_X\big[(\beta_k-i\pi)^2-(\beta_l-i\pi)^2\big],
 \end{aligned}
 \label{eq:finiteCurrent}
\end{equation}
\end{subequations}
where $K_k(X)=K(\beta_k)$ and $K_l(X)=K(\beta_l)$. Continuing the unique
projection from $S^3$ fixes the freedom to add a harmonic gradient on $\Hh$.

\paragraph{Lightlike limit.}
Let $P_k=\lambda v_k\to p_k$ and $P_l=\lambda v_l\to p_l$ for two
noncollinear lightlike momenta. As in Eq.~\eqref{eq:lightlikeRapidity},
\[
 \beta_k=\log\frac{2p_k\cdot X}{\lambda}+o(1),\qquad
 \beta_l=\log\frac{2p_l\cdot X}{\lambda}+o(1),\qquad
 \beta_{kl}=\log\frac{2p_k\cdot p_l}{\lambda^2}+o(1).
\]
Using $\coth\beta=1+O(e^{-2\beta})$ in Eq.~\eqref{eq:finiteCurrent}, we find
\begin{equation}
 \begin{aligned}
 J^T_{kl}(X)
 &=\big(\beta_{kl}-\beta_k-\beta_l+i\pi\big)\nabla_X(\beta_k-\beta_l)+o(1)\\
 &\longrightarrow \log(-r_{kl}(X))\,\nabla_X\log\frac{p_k\cdot X}{p_l\cdot X},
 \qquad r_{kl}(X)=\frac{p_k\cdot p_l}{2(p_k\cdot X)(p_l\cdot X)} .
 \end{aligned}
 \label{eq:currentLimit}
\end{equation}
Here $\log(-r)=\log r+i\pi$ for outgoing lines.\footnote{For other time
orientations, replace $i\pi$ in each kernel by $i\pi\nu_{AB}$, with
$\nu_{AB}=1$ for equal orientations and $0$ otherwise. The phase in
Eq.~\eqref{eq:currentLimit} becomes $i\pi(\nu_{kX}+\nu_{lX}-\nu_{kl})$.}
In the coordinates of Appendix~\ref{app:finiteFlux}, the gradient in
Eq.~\eqref{eq:currentLimit} is $2\nabla\sigma$, giving Eq.~\eqref{eq:axisCurrent}.
On any compact disk in $\Hh$, $p_k\cdot X$ and $p_l\cdot X$ are bounded
away from zero. The limit is therefore uniform on the disk and may be taken
inside the flux integral.
\newpage

\section{The magnetic field of two lightlike Wilson lines}
\label{app:finiteFlux}

We solve $-\operatorname{curl}_H\mathbf B_H=J^T_{kl}$ and show how
regularity fixes the $\pi^2$ term in Eq.~\eqref{eq:physicalMagneticField}.

\paragraph{Geometry of the pair.}
Choose the geodesic in Fig.~\ref{fig:pair_ampere}(a) as the axis.
Let $\sigma$ be the signed distance along it, $\rho$ the perpendicular
distance from $X$ to the axis, and $\varphi$ the angle around it.
In the orientation $(\rho,\sigma,\varphi)$,
\begin{equation}
 \begin{aligned}
 X&=(\cosh\rho\cosh\sigma,\ \sinh\rho\cos\varphi,\
      \sinh\rho\sin\varphi,\ \cosh\rho\sinh\sigma),\\
 \dd s_H^2&=\dd\rho^2+\cosh^2\rho\,\dd\sigma^2
            +\sinh^2\rho\,\dd\varphi^2 .
 \end{aligned}
 \label{eq:finiteAxisCoordinates}
\end{equation}
Without loss of generality, for each noncollinear pair we choose the
rest frame of $p_k+p_l$ with the $z$-axis along $p_l$ and rescale the
lightlike momenta to unit energy, so that $p_k=(1,0,0,-1)$ and
$p_l=(1,0,0,1)$. Then $p_k\cdot X=\cosh\rho\,e^\sigma$ and
$p_l\cdot X=\cosh\rho\,e^{-\sigma}$. Substituting in
Eqs.~\eqref{eq:invariants} and~\eqref{eq:lightlikePairCurrentMain} gives
\begin{equation}
 r=\frac{p_k\cdot p_l}{2(p_k\cdot X)(p_l\cdot X)}
   =\frac{1}{\cosh^2\rho},
 \qquad u_{kl}=2\sigma,
 \qquad J^T_{kl}=2\log(-r)\,\nabla\sigma .
 \label{eq:axisCurrent}
\end{equation}
With the metric on $\Hh$ in Eq.~\eqref{eq:finiteAxisCoordinates},
$\nabla\sigma=\cosh^{-2}\!\rho\,\partial_\sigma$, so the current in
Eq.~\eqref{eq:axisCurrent} is tangent to the $\sigma$ coordinate lines
at fixed $\rho$ and $\varphi$.

\paragraph{Integrating the curl equation.}
Reflection in the plane through the axis and $X$ preserves the source.
As an axial vector, $\mathbf B_H$ must therefore be normal to this plane.
Rotations around the axis then give
$\mathbf B_H=f_H(\rho,\sigma)\nabla\varphi$.
With the metric in Eq.~\eqref{eq:finiteAxisCoordinates},
\begin{equation}
 -\operatorname{curl}_H\mathbf B_H
 =\coth\rho\,\partial_\rho f_H\,\nabla\sigma
 -\frac{\partial_\sigma f_H}{\sinh\rho\cosh\rho}\,\nabla\rho .
 \label{eq:magneticCurl}
\end{equation}
The current in Eq.~\eqref{eq:axisCurrent} has no radial component, so
$\partial_\sigma f_H=0$. Equating the axial components and using
$\dd\log(-r)/\dd\rho=-2\tanh\rho$, we find
\begin{equation}
 \frac{\dd f_H}{\dd\rho}=2\tanh\rho\,\log(-r)
 =-\frac12\frac{\dd}{\dd\rho}\log^2(-r).
 \label{eq:magneticRadial}
\end{equation}
Integration gives the magnetic field up to one constant,
\begin{equation}
 \mathbf B_H=\left[-\frac12\log^2(-r)+C\right]\nabla\varphi .
 \label{eq:unfixedMagneticField}
\end{equation}

\paragraph{Fixing the constant.}
The behaviour of $\mathbf B_H$ as $\rho\to0$ determines the integration
constant $C$ in Eq.~\eqref{eq:unfixedMagneticField}. We show that the
circulation around the axis vanishes in this limit, giving the boundary
condition $f_H(0)=0$.

Let $D_\rho$ be the disk of radius $\rho$ at fixed $\sigma$ in
Fig.~\ref{fig:pair_ampere}(b). On its boundary, orient the unit tangent
$\hat{\mathbf e}_\varphi$ along increasing $\varphi$.
The metric~\eqref{eq:finiteAxisCoordinates} gives
$\dd\boldsymbol\ell=\hat{\mathbf e}_\varphi\sinh\rho\,\dd\varphi$
and $\nabla\varphi=\hat{\mathbf e}_\varphi/\sinh\rho$. Thus
\begin{equation}
 \oint_{\partial D_\rho}\mathbf B_H\cdot\dd\boldsymbol\ell
 =\int_0^{2\pi}\frac{f_H(\rho)}{\sinh\rho}\,\sinh\rho\,\dd\varphi
 =2\pi f_H(\rho).
 \label{eq:axisCirculation}
\end{equation}

Inside $D_\rho$ the radial integration variable $\rho'$ runs from $0$
at the centre to $\rho$ on the boundary. The area element is
$\dd A=\sinh\rho'\,\dd\rho'\,\dd\varphi$.
Along the unit vector $\hat{\mathbf e}_\sigma$ of increasing $\sigma$,
the current in Eq.~\eqref{eq:axisCurrent} has component
$J^T_{kl}\cdot\hat{\mathbf e}_\sigma
=2\log(-\operatorname{sech}^2\rho')/\cosh\rho'$.
This tends to $2i\pi$ on the axis. The regulated current converges
uniformly on the disk (Appendix~\ref{app:transverseSources}), so there
is no additional line current at its centre. The oriented normal for
increasing $\varphi$ is $-\hat{\mathbf e}_\sigma$. Using
$\operatorname{curl}_H\mathbf B_H=-J^T_{kl}$ in Stokes' theorem gives
\[
 2\pi f_H(\rho)
 =\int_{D_\rho} J^T_{kl}\cdot\hat{\mathbf e}_\sigma\,\dd A
 =4\pi\int_0^\rho \tanh\rho'\,
       \log(-\operatorname{sech}^2\rho')\,\dd\rho' .
\]
The magnitude of this flux is bounded by the maximum current density
times the disk area,
\[
 2\pi|f_H(\rho)|
 \leq \max_{D_\rho}|J^T_{kl}|\,2\pi\!\int_0^\rho\sinh\rho'\,\dd\rho'
 =\max_{D_\rho}|J^T_{kl}|\,2\pi(\cosh\rho-1)=O(\rho^2).
\]
Here $\cosh\rho-1=\rho^2/2+O(\rho^4)$. It follows that $f_H(0)=0$
and $|\mathbf B_H|=|f_H(\rho)|/\sinh\rho=O(\rho)$.

On the axis $r=\operatorname{sech}^2 0=1$ and $\log(-1)=i\pi$ on the
outgoing branch. Substituting $f_H(0)=0$ in
Eq.~\eqref{eq:unfixedMagneticField} fixes $C$,
\begin{equation}
 0=f_H(0)=-\frac12(i\pi)^2+C=\frac{\pi^2}{2}+C
 \quad\Longrightarrow\quad C=-\frac{\pi^2}{2}.
 \label{eq:magneticConstant}
\end{equation}
The field is therefore
\begin{equation}
 \boxed{\displaystyle
 \mathbf B_H=-\frac12\big[\log^2(-r)+\pi^2\big]\nabla\varphi .}
 \label{eq:regularMagneticField}
\end{equation}

\clearpage
\endgroup


\begin{thebibliography}{99}
\addcontentsline{toc}{section}{\refname}
\bibitem{Catani98}
S.~Catani,
\emph{The Singular behavior of QCD amplitudes at two loop order},
\href{https://doi.org/10.1016/S0370-2693(98)00332-3}{Phys. Lett. B \textbf{427} (1998) 161},
\href{https://arxiv.org/abs/hep-ph/9802439}{arXiv:hep-ph/9802439}.

\bibitem{StermanTejedaYeomans03}
G.F.~Sterman and M.E.~Tejeda-Yeomans,
\emph{Multiloop amplitudes and resummation},
\href{https://doi.org/10.1016/S0370-2693(02)03100-3}{Phys. Lett. B \textbf{552} (2003) 48},
\href{https://arxiv.org/abs/hep-ph/0210130}{arXiv:hep-ph/0210130}.

\bibitem{AybatDixonSterman06}
S.M.~Aybat, L.J.~Dixon and G.F.~Sterman,
\emph{The Two-loop soft anomalous dimension matrix and resummation at next-to-next-to leading pole},
\href{https://doi.org/10.1103/PhysRevD.74.074004}{Phys. Rev. D \textbf{74} (2006) 074004},
\href{https://arxiv.org/abs/hep-ph/0607309}{arXiv:hep-ph/0607309}.

\bibitem{GardiMagnea}
{E.~Gardi and L.~Magnea,
\emph{Factorization constraints for soft anomalous dimensions in QCD
scattering amplitudes}, JHEP \textbf{03} (2009) 079,
\href{https://arxiv.org/abs/0901.1091}{arXiv:0901.1091}.}

\bibitem{BecherNeubert09}
T.~Becher and M.~Neubert,
\emph{Infrared singularities of scattering amplitudes in perturbative QCD},
\href{https://doi.org/10.1103/PhysRevLett.102.162001}{Phys. Rev. Lett. \textbf{102} (2009) 162001},
\href{https://arxiv.org/abs/0901.0722}{arXiv:0901.0722}.

\bibitem{TopJetMatrix22}
B.~Chargeishvili, M.V.~Garzelli and S.-O.~Moch,
\emph{One-loop soft anomalous dimension matrices for $t\bar t j$ hadroproduction},
\href{https://arxiv.org/abs/2206.10977}{arXiv:2206.10977} (2022).

\bibitem{TopJetResum26}
B.~Chargeishvili,
\emph{Threshold resummation for top-quark pair production in association with a jet at the LHC},
\href{https://arxiv.org/abs/2611.11600}{arXiv:2611.11600} (2026).

\bibitem{Polyakov80}
A.M.~Polyakov,
\emph{Gauge Fields as Rings of Glue},
\href{https://doi.org/10.1016/0550-3213(80)90507-6}{Nucl. Phys. B \textbf{164} (1980) 171}.

\bibitem{DotsenkoVergeles80}
V.S.~Dotsenko and S.N.~Vergeles,
\emph{Renormalizability of Phase Factors in the Nonabelian Gauge Theory},
\href{https://doi.org/10.1016/0550-3213(80)90103-0}{Nucl. Phys. B \textbf{169} (1980) 527}.

\bibitem{BrandtNeriSato}
{R.~A.~Brandt, F.~Neri and M.-a.~Sato,
\emph{Renormalization of loop functions for all loops},
Phys.\ Rev.\ D \textbf{24} (1981) 879,
\href{https://doi.org/10.1103/PhysRevD.24.879}{doi:10.1103/PhysRevD.24.879}.}

\bibitem{KorchemskyRadyushkin87}
G.P.~Korchemsky and A.V.~Radyushkin,
\emph{Renormalization of the Wilson Loops Beyond the Leading Order},
\href{https://doi.org/10.1016/0550-3213(87)90277-X}{Nucl. Phys. B \textbf{283} (1987) 342}.

\bibitem{GardiEtAl}
E.~Gardi, L.~Lippstreu, A.~J.~McLeod, L.~Walsh, Z.~Zhu and E.~Zunino,
\emph{New analytic constraints for the soft anomalous dimension bootstrap at three loops},
arXiv:2611.31168.

\bibitem{BecherNeubertMassive09}
T.~Becher and M.~Neubert,
\emph{Infrared singularities of QCD amplitudes with massive partons},
\href{https://doi.org/10.1103/PhysRevD.79.125004}{Phys. Rev. D \textbf{79} (2009) 125004},
\href{https://arxiv.org/abs/0904.1021}{arXiv:0904.1021}.

\bibitem{MitovStermanSung09}
A.~Mitov, G.F.~Sterman and I.~Sung,
\emph{The Massive Soft Anomalous Dimension Matrix at Two Loops},
\href{https://doi.org/10.1103/PhysRevD.79.094015}{Phys. Rev. D \textbf{79} (2009) 094015},
\href{https://arxiv.org/abs/0903.3241}{arXiv:0903.3241}.

\bibitem{FerrogliaEtAl09}
A.~Ferroglia, M.~Neubert, B.D.~Pecjak and L.L.~Yang,
\emph{Two-loop divergences of scattering amplitudes with massive partons},
\href{https://doi.org/10.1103/PhysRevLett.103.201601}{Phys. Rev. Lett. \textbf{103} (2009) 201601},
\href{https://arxiv.org/abs/0907.4791}{arXiv:0907.4791}.

\bibitem{DixonGardiMagnea10}
L.J.~Dixon, E.~Gardi and L.~Magnea,
\emph{On soft singularities at three loops and beyond},
\href{https://doi.org/10.1007/JHEP02(2010)081}{JHEP \textbf{02} (2010) 081},
\href{https://arxiv.org/abs/0910.3653}{arXiv:0910.3653}.

\bibitem{AlmelidDuhrGardi16}
{\O}.~Almelid, C.~Duhr and E.~Gardi,
\emph{Three-loop corrections to the soft anomalous dimension in multileg scattering},
\href{https://doi.org/10.1103/PhysRevLett.117.172002}{Phys. Rev. Lett. \textbf{117} (2016) 172002},
\href{https://arxiv.org/abs/1507.00047}{arXiv:1507.00047}.

\bibitem{LiuSchalch}
{Z.~L.~Liu and N.~Schalch,
\emph{Infrared singularities of multi-leg QCD amplitudes with a massive
parton at three loops}, Phys.\ Rev.\ Lett.\ \textbf{129} (2022) 232001,
\href{https://arxiv.org/abs/2207.02864}{arXiv:2207.02864}.}

\bibitem{AlmelidEtAl}
\O.~Almelid, C.~Duhr, E.~Gardi, A.~McLeod and C.~D.~White,
\emph{Bootstrapping the QCD soft anomalous dimension},
JHEP \textbf{09} (2017) 073,
arXiv:1706.10162.

\bibitem{Regions}
{E.~Gardi and Z.~Zhu,
\emph{Computing the soft anomalous dimension with massless particles
using the method of regions},
JHEP \textbf{03} (2026) 173,
\href{https://arxiv.org/abs/2509.18017}{arXiv:2509.18017}.}

\bibitem{GardiZhu}
E.~Gardi and Z.~Zhu,
\emph{Infrared singularities of multileg amplitudes with a massive particle at three loops},
arXiv:2510.27567.

\bibitem{Kotikov91}
A.V.~Kotikov,
\emph{Differential equations method. New technique for massive Feynman diagrams calculation},
\href{https://doi.org/10.1016/0370-2693(91)90413-K}{Phys. Lett. B \textbf{254} (1991) 158}.

\bibitem{Remiddi97}
E.~Remiddi,
\emph{Differential equations for Feynman graph amplitudes},
\href{https://doi.org/10.1007/BF03185566}{Nuovo Cimento A \textbf{110} (1997) 1435},
\href{https://arxiv.org/abs/hep-th/9711188}{arXiv:hep-th/9711188}.

\bibitem{GehrmannRemiddi00}
T.~Gehrmann and E.~Remiddi,
\emph{Differential equations for two-loop four-point functions},
\href{https://doi.org/10.1016/S0550-3213(00)00223-6}{Nucl. Phys. B \textbf{580} (2000) 485},
\href{https://arxiv.org/abs/hep-ph/9912329}{arXiv:hep-ph/9912329}.

\bibitem{Henn13}
J.M.~Henn,
\emph{Multiloop integrals in dimensional regularization made simple},
\href{https://doi.org/10.1103/PhysRevLett.110.251601}{Phys. Rev. Lett. \textbf{110} (2013) 251601},
\href{https://arxiv.org/abs/1304.1806}{arXiv:1304.1806}.

\bibitem{BelitskyGorskyKorchemsky03}
A.V.~Belitsky, A.S.~Gorsky and G.P.~Korchemsky,
\emph{Gauge/string duality for QCD conformal operators},
\href{https://doi.org/10.1016/S0550-3213(03)00542-X}{Nucl. Phys. B \textbf{667} (2003) 3},
\href{https://arxiv.org/abs/hep-th/0304028}{arXiv:hep-th/0304028}.

\bibitem{ChienEtAl}
{Y.-T.~Chien, M.~D.~Schwartz, D.~Simmons-Duffin and I.~W.~Stewart,
\emph{Jet Physics from Static Charges in AdS},
Phys.\ Rev.\ D \textbf{85} (2012) 045010,
\href{https://arxiv.org/abs/1109.6010}{arXiv:1109.6010}.}

\bibitem{Duhr12}
C.~Duhr,
\emph{Hopf algebras, coproducts and symbols: an application to Higgs boson amplitudes},
\href{https://doi.org/10.1007/JHEP08(2012)043}{JHEP \textbf{08} (2012) 043},
\href{https://arxiv.org/abs/1203.0454}{arXiv:1203.0454}.

\bibitem{AbreuBrittoDuhrGardi14}
S.~Abreu, R.~Britto, C.~Duhr and E.~Gardi,
\emph{From multiple unitarity cuts to the coproduct of Feynman integrals},
\href{https://doi.org/10.1007/JHEP10(2014)125}{JHEP \textbf{10} (2014) 125},
\href{https://arxiv.org/abs/1401.3546}{arXiv:1401.3546}.

\bibitem{BourjailyEtAl21}
J.L.~Bourjaily, H.~Hannesdottir, A.J.~McLeod, M.D.~Schwartz and C.~Vergu,
\emph{Sequential Discontinuities of Feynman Integrals and the Monodromy Group},
\href{https://doi.org/10.1007/JHEP01(2021)205}{JHEP \textbf{01} (2021) 205},
\href{https://arxiv.org/abs/2007.13747}{arXiv:2007.13747}.

\bibitem{Bargiela25}
{
P.~Bargie{\l}a,
\emph{Integrated Unitarity for Scattering Amplitudes},
\href{https://doi.org/10.1007/JHEP05(2025)004}{JHEP \textbf{05} (2025) 004},
\href{https://arxiv.org/abs/2403.18047}{arXiv:2403.18047}.}

\bibitem{FerrogliaEtAlLong09}
A.~Ferroglia, M.~Neubert, B.D.~Pecjak and L.L.~Yang,
\emph{Two-loop divergences of massive scattering amplitudes in non-abelian gauge theories},
\href{https://doi.org/10.1088/1126-6708/2009/11/062}{JHEP \textbf{11} (2009) 062},
\href{https://arxiv.org/abs/0908.3676}{arXiv:0908.3676}.

\bibitem{HennMilloyYan24}
J.M.~Henn, C.~Milloy and K.~Yan,
\emph{A new method for calculating the soft anomalous dimension matrix for massive particle scattering},
\href{https://doi.org/10.1007/JHEP04(2024)117}{JHEP \textbf{04} (2024) 117},
\href{https://arxiv.org/abs/2310.10145}{arXiv:2310.10145}.

\bibitem{GardiZhuProgress26}
E.~Gardi and Z.~Zhu,
\emph{Progress on the soft anomalous dimension in QCD},
\href{https://arxiv.org/abs/2604.19232}{arXiv:2604.19232} (2026).


\bibitem{LippstreuPrague26}
{
L.~Lippstreu,
\emph{Boxing Wilson Lines: A d'Alembertian Method for the Soft Anomalous Dimension},
talk at Prague Spring Amplitudes, Prague, 11 May 2026,
\href{https://indico.cern.ch/event/1625739/contributions/7064308/attachments/3275654/5852463/Spring_Amplitudes_dalembertian_Luke_Lippstreu.pdf}{slides}.}

\bibitem{GardiSmillieWhite11}
E.~Gardi, J.M.~Smillie and C.D.~White,
\emph{On the renormalization of multiparton webs},
\href{https://doi.org/10.1007/JHEP09(2011)114}{JHEP \textbf{09} (2011) 114},
\href{https://arxiv.org/abs/1108.1357}{arXiv:1108.1357}.

\bibitem{GardiWebs}
{E.~Gardi, \emph{From webs to polylogarithms},
JHEP \textbf{04} (2014) 044,
\href{https://arxiv.org/abs/1310.5268}{arXiv:1310.5268}.}

\bibitem{FalcioniEtAl14}
G.~Falcioni, E.~Gardi, M.~Harley, L.~Magnea and C.D.~White,
\emph{Multiple Gluon Exchange Webs},
\href{https://doi.org/10.1007/JHEP10(2014)010}{JHEP \textbf{10} (2014) 010},
\href{https://arxiv.org/abs/1407.3477}{arXiv:1407.3477}.

\bibitem{BroedelEtAlSunrise18}
J.~Broedel, C.~Duhr, F.~Dulat and L.~Tancredi,
\emph{Elliptic polylogarithms and iterated integrals on elliptic curves II: an application to the sunrise integral},
\href{https://doi.org/10.1103/PhysRevD.97.116009}{Phys. Rev. D \textbf{97} (2018) 116009},
\href{https://arxiv.org/abs/1712.07095}{arXiv:1712.07095}.

\bibitem{BecherNeubert20}
T.~Becher and M.~Neubert,
\emph{Infrared singularities of scattering amplitudes and N$^{3}$LL resummation for $n$-jet processes},
\href{https://doi.org/10.1007/JHEP01(2020)025}{JHEP \textbf{01} (2020) 025},
\href{https://arxiv.org/abs/1908.11379}{arXiv:1908.11379}.

\bibitem{HennKorchemskyMistlberger20}
J.M.~Henn, G.P.~Korchemsky and B.~Mistlberger,
\emph{The full four-loop cusp anomalous dimension in $\mathcal{N}=4$ super Yang-Mills and QCD},
\href{https://doi.org/10.1007/JHEP04(2020)018}{JHEP \textbf{04} (2020) 018},
\href{https://arxiv.org/abs/1911.10174}{arXiv:1911.10174}.

\bibitem{VonManteuffelPanzerSchabinger20}
A.~von Manteuffel, E.~Panzer and R.M.~Schabinger,
\emph{Cusp and collinear anomalous dimensions in four-loop QCD from form factors},
\href{https://doi.org/10.1103/PhysRevLett.124.162001}{Phys. Rev. Lett. \textbf{124} (2020) 162001},
\href{https://arxiv.org/abs/2002.04617}{arXiv:2002.04617}.

\bibitem{SphereVectors}
F.~De Cesare, L.~Di Pietro and M.~Serone,
\emph{Free energy on the sphere for non-abelian gauge theories},
JHEP \textbf{04} (2023) 099,
\href{https://arxiv.org/abs/2212.11848}{arXiv:2212.11848}.

\bibitem{MeiMo}
J.~Mei and Y.~Mo,
\emph{From on-shell amplitude in AdS to cosmological correlators: gluons and gravitons},
\href{https://arxiv.org/abs/2410.04875}{arXiv:2410.04875}.

\bibitem{BognerWeinzierl}
{C.~Bogner and S.~Weinzierl, \emph{Periods and Feynman integrals},
J.\ Math.\ Phys.\ \textbf{50} (2009) 042302,
\href{https://arxiv.org/abs/0711.4863}{arXiv:0711.4863}, Sec.~5.}

\bibitem{Deligne}
{P.~Deligne, \emph{\'Equations diff\'erentielles \`a points singuliers
r\'eguliers}, Lecture Notes in Mathematics \textbf{163}, Springer (1970),
II.7.9, III.1.8 and III.2.3,
\href{https://publications.ias.edu/sites/default/files/Number9.pdf}{primary text}, with the 
\href{https://publications.ias.edu/sites/default/files/Erratum\%20to\%20SLN\%20163.pdf}{author's erratum}.}

\bibitem{FeigeSchwartz}
{I.~Feige and M.~D.~Schwartz,
\emph{Hard-Soft-Collinear Factorization to All Orders},
Phys.\ Rev.\ D \textbf{90} (2014) 105020,
\href{https://arxiv.org/abs/1403.6472}{arXiv:1403.6472}.}

\bibitem{MitovMoch}
{A.~Mitov and S.~Moch,
\emph{The singular behavior of massive QCD amplitudes},
JHEP \textbf{05} (2007) 001,
\href{https://arxiv.org/abs/hep-ph/0612149}{arXiv:hep-ph/0612149}.}


\end{thebibliography}
\end{document}